\documentclass[letterpaper]{article}
\usepackage[preprint]{aaai2027}
\usepackage[hyphens]{url}
\usepackage{graphicx}
\usepackage{natbib}
\usepackage{caption}
\usepackage{booktabs}
\usepackage{xcolor}
\definecolor{EditMark}{RGB}{0,0,0}
\usepackage{amsmath,amssymb,amsthm,mathtools}
\allowdisplaybreaks

\makeatletter
\renewcommand{\@seccntformat}[1]{%
  \ifnum\value{section}>9\relax
    {\color{EditMark}\csname the#1\endcsname}\quad
  \else\csname the#1\endcsname\quad\fi}
\makeatother

\newtheorem{theorem}{Theorem}
\newtheorem{proposition}{Proposition}

\newtheorem{lemma}{Lemma}
\newtheorem{definition}{Definition}
\newenvironment{revision}{\begingroup\color{EditMark}}{\endgroup}

\newtheorem{generaltheorem}{Theorem}[section]
\newtheorem{generalcorollary}[generaltheorem]{Corollary}
\newtheorem{generalproposition}[generaltheorem]{Proposition}
\theoremstyle{remark}
\newtheorem{remark}{Remark}

\newcommand{\E}{\mathbb{E}}
\newcommand{\ket}[1]{|#1\rangle}
\newcommand{\bra}[1]{\langle #1|}

\newcommand{\dd}{\mathrm{d}}
\newcommand{\Rub}{\mathrm{Rub}}
\newcommand{\BF}{\mathrm{BF}}

\title{Quantum Implementations of Social-Norm Filters for Equality in Multiagent Bargaining}
\author{
    Guy Gedalya\textsuperscript{\rm 1},
    Eliahu Cohen\textsuperscript{\rm 2},
    Sarit Kraus\textsuperscript{\rm 1}
}
\affiliations{
    \textsuperscript{\rm 1}Department of Computer Science, Bar Ilan University, Ramat Gan, Israel\\
    \textsuperscript{\rm 2}Faculty of Engineering and the Institute of Nanotechnology and Advanced Materials,\\
    Bar-Ilan University, Ramat Gan 5290002, Israel\\
    guygedalya@gmail.com, eliahu.cohen@biu.ac.il, sarit@cs.biu.ac.il
}

\begin{document}
\maketitle

\begin{abstract}
Classical bargaining predicts that self-interested agents exploit proposal power,
whereas human bargaining is often less unequal. We ask whether a protocol can
impose norm-like pressure toward equality without changing agents' utilities,
internal architectures, or classical bargaining actions.

We introduce an \emph{implementation filter}: after a protocol selects or accepts
an allocation $a$, a fixed, nonstrategic unit implements it with public
probability $p_\nu(a)$; otherwise, the original continuation or failure rule
applies. This poses two challenges. First, $p_\nu(a)$ must reshape equilibrium
incentives. We construct calibrated filters for dictator allocation, Rubinstein
alternating-offers bargaining, and $N$-player unanimity bargaining. Within the
stated proposal domains and equilibrium classes, $\nu=0$ reproduces the corresponding classical equilibrium allocation, increasing $\nu$ monotonically reduces
dictator or proposer advantage, and $\nu=1$ yields equal division.

Second, agents must know $p_\nu(a)$ but not the realized filter outcome when
acting; the implementation should also support distributed execution and
statistical auditing. We design entanglement-based
realizations of the three filters. Under the stated assumptions, entanglement
makes outcomes unpredictable when agents act and enables partial physical audits
through Bell and multipartite-state tests. Component-level IBM experiments for the alternating-offers
and unanimity filters broadly preserve the predicted ordering of pass
probabilities. They validate implementation components, not complete bargaining
games or strategic behavior. The framework provides a mechanism-design primitive
for norm-aligned multiagent systems and human--agent negotiation.
\end{abstract}

\section{Introduction}

Autonomous agents increasingly allocate compute, divide revenue, assign tasks,
negotiate data-use rights, and make collective decisions.
Alignment in such systems concerns not only what agents report, but also how
they exercise strategic power. We therefore ask a complementary
mechanism-design question: can constraints that encode behavioral norms be
imposed without changing the agents' specified utilities, internal
architectures, or classical bargaining actions?


The question is motivated by the gap between classical and human bargaining.
Under own-payoff maximization, a dictator keeps the entire unit pie. In
Rubinstein alternating-offers bargaining, the stationary proposer share is
$x_{\Rub}=1/(1+\delta)$ for discount factor $\delta\in(0,1)$
\citep{rubinstein1982perfect}. In Baron--Ferejohn bargaining with unanimity, a
symmetric stationary equilibrium gives the proposer
$x^{\BF}=1-\frac{(N-1)\delta}{N}$,
which exceeds the equal share $1/N$ whenever $\delta<1$
\citep{baron1989bargaining}. Human behavior often remains self-interested but
is less unequal: responders reject positive but unequal ultimatum offers, and
dictators often transfer positive amounts even when recipients cannot punish
them \citep{guth1982experimental,forsythe1994fairness,engel2011dictator}.

Behavioral research attributes part of this pattern to social norms, which can
make a profitable action inappropriate or costly without removing material
self-interest
\citep{coleman1990foundations,elster1989social,bicchieri2006grammar,
krupka2013identifying}. We use this literature as design motivation and propose
an \emph{implementation filter} that steers equilibrium allocations toward
equality. Agents interacting with humans also motivate the problem because
strategies for fully rational opponents can perform poorly against people
\citep{lin2010automated}, while fairness-aware agents have improved subjective
and negotiated outcomes \citep{chawla2023selfish}.

An implementation filter is indexed by $\nu\in[0,1]$. Once the protocol selects
or accepts an allocation $a$, the filter implements it with probability
$p_\nu(a)$; otherwise, the game's original continuation or failure rule
applies. A fixed, nonstrategic unit applies this public mapping. It changes
implementation reliability, but not the agents' utilities, internal
architectures, or classical bargaining actions. Our equilibrium analysis
assumes faithful execution of the announced mapping.

This raises two challenges. The first is strategic: choosing $p_\nu(a)$ so that
stronger filtering reduces the equilibrium advantage of the dictator or
proposer. The choice is nontrivial because implementation probabilities change
immediate payoffs and, in dynamic games, acceptance thresholds and continuation
values. We design calibrated functions for dictator allocation, Rubinstein
alternating-offers bargaining, and $N$-player unanimity bargaining. The
$\nu=0$ calibration reproduces the corresponding classical equilibrium allocation. As $\nu$
increases, the equilibrium dictator or proposer share decreases monotonically,
and at $\nu=1$ the equilibrium reaches equal division within the stated
equilibrium classes.

The second challenge is implementation. The equilibrium path requires agents
to know the public function $p_\nu(a)$, but not whether the filter will pass when
they act. Otherwise, a proposer can condition its demand on the result and avoid
the implementation risk that changes its incentives. The implementation should
also support distributed execution and statistical auditing. Matching output
frequencies is insufficient: a classical device can use a fixed pseudorandom
seed to predetermine every outcome. If an agent knows or can infer that seed,
the implementation risk vanishes even when aggregate frequencies appear
correct. Ruling this out requires software, hardware, or cryptographic
attestation.

We address this challenge with entanglement-based quantum filters, building on
work on quantum games and multiagent coordination
\citep{nielsen2010quantum,eisert1999quantum,huberman2003quantum,
chen2007behavior}. Public bargaining messages, $a$, and $\nu$ determine fixed
local operations and a final measurement. The quantum layer realizes the same
strategic pass rule. The architecture can be centralized or distributed; a new
game changes the public mapping from actions to operations, not the underlying
implementation principle. Under the stated trust, sampling, independence, and
Bell-test assumptions, interleaved two-party Bell tests can rule out outputs
generated only from prearranged classical randomness and separate local response
rules. Multipartite entangled-state tests similarly assess consistency with the
intended shared state
\citep{bell1964einstein,clauser1969proposed,pironio2010random,
pallister2018optimal,wei2020verifying}. Thus, under these assumptions, the
quantum architecture naturally supports the required unpredictability,
distributed execution, and partial physical auditability. 

\paragraph{Contributions.}
The paper has two main contributions. First, it formalizes public post-decision
filters and designs calibrated functions $p_\nu(a)$ for three representative
games. Within the stated proposal domains and equilibrium classes, it proves
for each game a unique equilibrium path that reproduces the corresponding classical equilibrium allocation,
monotonically reduces dictator or proposer advantage, and reaches equal division
at $\nu=1$. Second, it designs centralized and distributed entanglement-based
implementations of these functions and states the scope of their Bell and
multipartite-state audits. Component-level IBM experiments for the
alternating-offers and unanimity filters provide supporting evidence that noisy
hardware preserves the required ordering of pass probabilities. They do not
execute the full bargaining games or test strategic behavior.

\section{Related Work}

\textbf{Social norms and behavioral bargaining.}
Social norms guide behavior through shared rules and expectations
\citep{coleman1990foundations,elster1989social,bicchieri2006grammar}.
Experiments show that people reject unequal offers and often share even when the
other party cannot punish them
\citep{guth1982experimental,forsythe1994fairness,engel2011dictator}. The size of
these effects varies across societies and settings
\citep{camerer2003behavioral,henrich2005economic}. Models capture reciprocity,
aversion to unequal payoffs, and judgments of appropriate conduct
\citep{fehr1999theory,bolton2000erc,krupka2013identifying}. Delegation to automated agents can also change responses to inequity \citep{katz2008inequity}. We use these results 
only as design motivation. The agents remain self-interested; the protocol
supplies the norm-like pressure.

\textbf{Bargaining institutions and breakdown risk.}
Baron--Ferejohn bargaining shows how proposal power shapes allocations in
committees \citep{baron1989bargaining}, while experimental work shows that
voting rules affect both delay and resource division
\citep{miller2013decision,palfrey2016experiments}. Communication further changes
these outcomes: under majority rule, it can strengthen the proposer
\citep{agranov2014communication,baranski2015communication}, whereas under
unanimity it can reduce delay and inequality
\citep{agranov2019unanimity}. Fair revenue sharing has also been studied in coalition formation \citep{kraus2004compromising}. Our model leaves the bargaining actions and 
unanimity rule unchanged and instead alters only the probability that an
accepted allocation is implemented. Classical bargaining also studies exogenous breakdown risk during negotiation
\citep{binmore1986nash}. Here, the risk is designed rather than fixed: an
accepted allocation $a$ is implemented with public probability $p_\nu(a)$.
Because this probability depends on $a$, it changes equilibrium incentives.

\textbf{Norms and human--agent negotiation.}
Normative multiagent systems study social laws, obligations, sanctions, and
compliance \citep{shoham1995social,boella2006introduction,grosz2002influence}. Automated 
negotiation studies protocols and strategies for autonomous bargaining
\citep{aydougan2026comp25,fossey2025argument,jennings2001automated,kraus1997negotiation,kraus1995multiagent,hazon2024negotiation}, while algorithmic mechanism design combines 
incentives with computational constraints \citep{nisan2001algorithmic}.
Human-facing agents also need behavioral modeling because strategies for fully
rational opponents can perform poorly against people
\citep{lin2010automated,kraus2008resolving,chawla2023selfish}. CICERO combines
language modeling with strategic planning in Diplomacy
\citep{bakhtin2022humanlevel}. Our filter acts at a different layer. It neither
selects offers nor generates dialogue. It changes only the implementation
probability after the strategic choice.

\textbf{Alignment and social-norm resources.}
Alignment methods learn objectives or policies from human behavior and feedback
\citep{hadfieldmenell2016cooperative,christiano2017deep,ouyang2022training}.
Norm datasets and benchmarks represent or evaluate social behavior
\citep{forbes2020social,ziems2023normbank,zhou2024sotopia,wang2024towards}.
{\color{EditMark}
These approaches shape an agent’s learned objectives or action-selection policy. Our filter operates at the protocol level, assigning an implementation probability to each outcome while preserving the agent’s primitive utility function and architecture. The resulting incentives can lead self-interested agents to adopt different equilibrium strategies.}

\textbf{Classical mediation and verifiable randomness.}
Trusted mediators or devices can collect messages, coordinate recommendations, and sample $p_\nu(a)$, preserving the same expected payoffs and equilibria \citep{forges1986approach,myerson1986multistage}. The challenge is proving that outcomes were not predetermined, biased, or selectively revealed. Centralized randomizers require direct trust, while distributed beacons require cryptographic, communication, participation, and liveness assumptions, and must resist aborts, corruption, and delays \citep{schindler2020hydrand,choi2023sok}.
Our quantum construction offers a physically testable alternative. Under Bell-test assumptions, nonlocal correlations can certify fresh randomness, including expansion secure against quantum side information \citep{zhang2020lowlatency,liu2021device,shalm2021device}. Self-testing can also check consistency with the claimed entangled resource \citep{supic2020selftesting,zhang2020experimental}. Unlike classical output frequencies, these observations provide statistical evidence that outcomes were not fixed by a hidden seed. The message-to-operation mapping, device isolation, test-round selection, and faithful implementation remain trusted.

\textbf{Quantum games and post-strategic implementation.}
Quantum game theory lets quantum operations and entanglement affect outcomes
\citep{meyer1999quantum,eisert1999quantum,flitney2002introduction}. Classical
correlation devices coordinate random choices, while quantum signals can support
additional correlations in some games
\citep{aumann1974subjectivity,lamura2005correlated}. Entanglement has also been
used for multiagent coordination and resource allocation
\citep{huberman2003quantum,chen2007behavior}, and quantum protocols have been
proposed for auctions \citep{hogg2007quantum}.

Recent quantum negotiation models make reversible quantum transformations,
called unitary operations, part of the players' strategies
\citep{smolinski2026quantum}. Our agents retain their original classical
choices: allocations, offers, acceptances, and vetoes. The quantum test runs only
after these choices and decides whether the selected outcome is implemented.
Thus, this is a post-strategic implementation mechanism, not another quantum
bargaining game.

\section{Quantum Preliminaries for Implementation Filters}

We briefly review the quantum concepts needed for the mechanisms below. A circuit-level description of state preparation and projection tests appears in Appendix~\ref{app:circuits}; for a standard introduction to quantum information, see \citet{nielsen2010quantum}. The purpose of the quantum layer in this paper is not to replace the agents' classical bargaining actions. Agents still choose ordinary allocations, offers, acceptances, and vetoes. The quantum system is used only as an implementation layer that determines whether an accepted classical outcome is successfully implemented.

We use Dirac notation. A qubit is a two-level quantum system with computational basis states $\lvert 0\rangle$ and $\lvert 1\rangle$. A pure one-qubit state has the form
\begin{equation}
  \alpha \lvert 0\rangle + \gamma \lvert 1\rangle,
  \qquad
  |\alpha|^2 + |\gamma|^2 = 1.
\end{equation}
An $N$-qubit system is represented in the tensor-product space spanned by basis states such as $\ket{0}^{\otimes N}$ and $\ket{1}^{\otimes N}$. A pure state is entangled when it cannot be written as a product of independent local states. The main multipartite reference state used in this paper is the $N$-qubit GHZ state,
\begin{equation}\label{GHZ}
  \lvert \mathrm{GHZ}_N\rangle
  =
  \frac{\lvert 0\rangle^{\otimes N}+\lvert 1\rangle^{\otimes N}}{\sqrt{2}}.
\end{equation}

\paragraph{Quantum implementation unit.}
The \emph{quantum implementation unit} is an automated, nonstrategic computational component of the bargaining protocol. It is not a player, mediator, arbitrator, or bargaining agent. The unit has no preferences, payoff function, private information, or strategic discretion.

The agents submit only the classical actions specified by the bargaining game, such as allocations, proposals, acceptances, and vetoes. The quantum implementation unit receives these classical messages and mechanically maps them to the publicly specified quantum circuit. It prepares and maintains the quantum state, applies the prescribed quantum operations, performs the final projection or parity test, and reports whether the implementation test passes or fails.

The mapping from classical messages to quantum operations is fixed in advance and is common knowledge. Therefore, conditional on the agents' messages, the unit cannot choose which operation or measurement to perform. Throughout the paper, we refer to this component simply as the \emph{implementation unit}.

We study a centralized architecture in which the quantum state and all quantum operations remain inside the implementation unit. A distributed architecture is also possible: the unit may distribute entangled subsystems to the agents, who apply prescribed local operations and return the subsystems for the final measurement. The centralized architecture is used here because it is operationally simpler and corresponds directly to our hardware demonstrations.

If the post-operation state is $\lvert \phi\rangle$ and the accepting target state is $\lvert \psi\rangle$, then the probability of successful implementation is given by the Born rule:
\begin{equation}
  \Pr(\mathrm{pass})
  =
  \left|\langle \psi \mid \phi\rangle\right|^2.
\end{equation}

Throughout, $\nu$ is a normalized implementation-control parameter. It equals concurrence in Game I, concurrence squared in Game II, and is a reduced-form control parameter in Game III. 

Operationally, the projection tests can be implemented by applying the inverse of the state-preparation circuit and then measuring in the computational basis. For example, to test whether an $N$-qubit state has overlap with $\lvert \mathrm{GHZ}_N\rangle$, the implementation unit applies the inverse GHZ-preparation circuit and accepts only the outcome $0^N$. This is the circuit-level interpretation used in the component-level IBM demonstrations below.
The equilibrium analysis below is therefore classical in its strategic objects and quantum only in its implementation probabilities.

\section{Framework: Entanglement-Based Norm Filters}
{\color{EditMark}
Let $a$ denote a submitted allocation and $\nu\in[0,1]$ the filter strength.
After the protocol's approval rule is met, the filter implements $a$ with
probability $p_\nu(a)$. Otherwise, the stated continuation or failure rule
applies. In the three constructions below, $p_\nu(a)$ is weakly decreasing in
the proposer or dictator share. The strategic assumption is the
\emph{conditional} law
\[
\Pr(\mathrm{pass}\mid a,\mathrm{approval},\mathcal I_i)=p_\nu(a),
\]
where $\mathcal I_i$ is an agent's information when acting. Matching aggregate
frequencies or certifying an entangled resource alone does not establish this
law. Implementation always requires both classical approval and a circuit
pass, so noisy veto diagnostics cannot override non-consent.
}

Two principles guide the construction. First, strategic actions remain classical within each game's stated proposal domain. The mechanism does not ask agents to choose arbitrary unitary strategies. Second, veto or non-consent remains meaningful. In the unanimity model, any veto maps the state outside the accepting GHZ subspace, so the implementation probability is zero.

\paragraph{From implementation probabilities to equilibrium incentives.}
Across the three games, the same logic connects the circuit to strategic behavior. A classical action $a$ selects a publicly fixed circuit and therefore a pass probability $p_\nu(a)$. The allocation associated with that action is obtained only when the test passes; otherwise the protocol delivers the specified continuation or failure payoff. Thus the strategic object is the expected payoff induced by $p_\nu$, not a choice over quantum operations. The filter is calibrated so that $\nu=0$ reproduces the relevant classical equilibrium. Increasing $\nu$ then changes the tradeoff between demanding a larger share and preserving implementation reliability. The equilibrium proofs establish a unique crossing of these forces: the proposer or dictator's gain from demanding more is eventually offset by the lower probability of implementation. This is the common mechanism behind the monotone movement toward equality.

\begin{proposition}[Equilibrium single-crossing principle]
\label{prop:norm-filter-principle}
{\color{EditMark}Let $C=C(\nu)$ be continuously differentiable with
$C'(\nu)>0$.} Suppose that the stationary equilibrium share $x^*(C)$ is the unique
root of
\[
  F(C,x)=K(C,x)-G(C,x)=0
\]
on the relevant interval, with
\[
  F_x(C,x)>0,
  \qquad
  F_C(C,x)>0.
\]
Then the equilibrium share is strictly decreasing in $\nu$:
\[
  \frac{\dd x^*(\nu)}{\dd\nu}
  =
  -\frac{F_C(C(\nu),x^*(\nu))C'(\nu)}
  {F_x(C(\nu),x^*(\nu))}
  <0.
\]
\end{proposition}
\noindent\emph{Sketch.} The result follows by implicit differentiation of the
complete stationary equilibrium equation. It does not require the pointwise
slope of the implementation probability to become steeper at every proposal.
A proof and the precise interpretation are provided in Appendix~\ref{app:single-crossing}.

\section{Game I: Dictator Allocation}
\label{sec:game-i}
\textbf{Classical benchmark.} In the classical dictator game, the
dictator chooses an allocation $(x_D,x_R)$ of a unit pie, while the
recipient is passive. If the dictator's utility is
$u_D(x_D,x_R)=x_D$, the unique utility-maximizing allocation is $(1,0)$.

\textbf{Proposal domain.} The main formulation studies proposals satisfying
\[
  x_D\in\left[\frac12,1\right],
  \qquad
  x_R=1-x_D.
\]
Thus the proposal path runs from $(1,0)$, where the dictator receives
the entire pie, to equal division.
This domain contains the entire equilibrium path analyzed below. A parallel full-domain formulation allowing every allocation
$x_D\in[0,1]$ is provided in Appendix~\ref{app:game-i-full-domain}; its equilibrium
characterization is unchanged.

\textbf{Quantum implementation.} The dictator chooses an angle $\theta\in[0,\pi]$ and $t=\dfrac{1+\cos\theta}{2}$. The proposed allocation is
\[
  x_R(t)=t^2-\dfrac{1}{2}t^3,\qquad x_D(t)=1-x_R(t).
\]
The implementation unit prepares $\cos\lambda\ket{00}+\sin\lambda\ket{11}$, and $\nu=\sin(2\lambda)$. Based on the dictator's classical angle, the implementation unit applies a local phase rotation, and implementation occurs when an $X$-basis parity test is positive:
\[
  P_\nu(t)=\dfrac{1-\nu}{2}+\nu t.
\]
The dictator maximizes $U_D(t;\nu)=P_\nu(t)x_D(t)$.

\begin{theorem}[Dictator filter]
\label{thm:dictator-filter}
For every $\nu\in[0,1]$ there is a unique equilibrium $t^*(\nu)$. It satisfies $t^*(0)=0$, $t^*(1)=1$, and for $\nu\in(0,1)$,
\[
  \nu=\dfrac{t^*(4-3t^*)}{8(t^*)^3-15(t^*)^2+4t^*+4}.
\]
Moreover, $t^*(\nu)$ is strictly increasing, so $x_D^*(\nu)$ strictly decreases and $x_R^*(\nu)$ strictly increases in $\nu$.
\end{theorem}

\paragraph{Equilibrium logic.}
The mechanism creates a transparent tradeoff. At $\nu=0$, $P_0(t)=1/2$ is independent of the proposal, so the dictator simply maximizes $x_D(t)$ and selects $t=0$. For $\nu>0$, raising $t$ increases implementation reliability but also raises the recipient's share. Differentiating $U_D$ gives a first-order condition that can be written as $\nu=h(t)$, where the right-hand side is the expression displayed in Theorem~\ref{thm:dictator-filter} and is strictly increasing from zero to one. Hence there is exactly one optimizer for every filter strength. Because the inverse $h^{-1}$ is increasing and $x_R(t)$ is increasing, stronger filtering raises the recipient share and reduces the dictator share. At $\nu=1$, the reliability gain is strong enough to make equal division optimal.

\section{Game II: Alternating Offers Bargaining}
\label{sec:game-ii}
\textbf{Classical benchmark.} In Rubinstein bargaining with common discount factor $\delta\in(0,1)$, the stationary proposer share is $x_{\Rub}=\dfrac{1}{1+\delta}$ \citep{rubinstein1982perfect}.

\textbf{Quantum implementation.} The proposer chooses a classical split $(x,1-x)$ and the responder accepts or rejects. The implementation unit prepares and maintains the two-qubit reference state
$\ket{\psi_\nu}=\cos(\alpha_\nu)\ket{00}+\sin(\alpha_\nu)\ket{11}$, where
$\nu=\sin^2(2\alpha_\nu)$. If the responder accepts, the unit applies the publicly specified quantum operation determined by the proposer’s classical offer and performs a projection test onto the reference state. With $\lambda_\delta=\dfrac{2}{\sqrt{1-\delta}}$, calibrated $\beta_\delta\in(0,1)$, and $C_\nu=\beta_\delta+(1-\beta_\delta)\nu$, the implementation probability is
\begin{equation}
p_\nu(x)=1-C_\nu\left(1-\dfrac{1}{(1+\lambda_\delta x)^2}\right).
\end{equation}
If the responder rejects, the implementation unit applies the prescribed reject operation, which gives zero ideal implementation probability. The calibration condition chooses $\beta_\delta$ so that $x^*(0)=x_{\Rub}$.

\begin{theorem}[Alternating-offers filter]
\label{thm:alternating-filter}
For every $\delta\in(0,1)$ and $\nu\in[0,1]$, there is a unique role-symmetric stationary subgame-perfect equilibrium within role-stationary cutoff strategies. After every history, the proposer offers
$(x^*(\nu),1-x^*(\nu))$. The responder accepts an offer $(y,1-y)$
if and only if
\[
1-y\geq\delta V_P^*(\nu),
\]
where the equilibrium continuation values satisfy
\[
V_P^*=q^*x^*+(1-q^*)\delta V_R^*,\qquad
V_R^*=q^*(1-x^*)+(1-q^*)\delta V_P^*,
\]
with $q^*=p_\nu(x^*)$. The proposer share $x^*(\nu)$ lies in
$\left[\dfrac12,\dfrac{1}{1+\delta}\right]$, satisfies
\[
x^*(0)=\dfrac{1}{1+\delta},\qquad x^*(1)=\dfrac12,
\]
and is strictly decreasing in $\nu$.
\end{theorem}

\paragraph{Equilibrium logic.}
Given the continuation values in
Theorem~\ref{thm:alternating-filter}, accepting an offer $(y,1-y)$
gives the responder
\[
p_\nu(y)(1-y)+(1-p_\nu(y))\delta V_P^*,
\]
whereas rejection gives $\delta V_P^*$. Hence, the responder accepts
if and only if $1-y\geq\delta V_P^*$. Holding the proposer's discounted
continuation payoff $z=\delta V_R^*$ fixed, the proposer chooses an
accepted offer $y$ to maximize
\[
z+p_\nu(y)(y-z).
\]
An interior optimum therefore satisfies $p_\nu(y)+p_\nu'(y)(y-z)=0$. The calibration of $\beta_\delta$ makes the Rubinstein share satisfy this condition at $\nu=0$. The proof shows that the resulting stationary crossing is unique, lies inside the acceptance region, and moves downward as $C_\nu$ increases. This gives the endpoint and monotonicity claims without changing the agents' classical offer and veto actions.

The complete proof of Theorem~\ref{thm:alternating-filter}, including the
calibration, unique-crossing argument, global proposer optimality, and exclusion
of a binding acceptance-boundary equilibrium, is provided in Appendix~\ref{app:game-ii}.

\section{Game III: $N$-Player Unanimity Bargaining}
\label{sec:game-iii}
\textbf{Classical benchmark.} In the unanimity Baron--Ferejohn benchmark, one of $N$ agents is chosen randomly to be the proposer, all responders must accept, and the stationary proposer share is
\[
  x^{BF}=1-\dfrac{(N-1)\delta}{N}.
\]
The equal split is $x^{EQ}=\dfrac{1}{N}$.

\textbf{Proposal family and equilibrium class.} The proposer chooses a personal
share $x\in[0,1]$, and the remaining surplus is divided equally among the
$N-1$ responders. We study responsive agreement equilibria: symmetric
stationary cutoff strategies with stage-undominated voting, acceptance at
indifference, and unanimous on-path agreement. This is the standard
agreement-focused refinement and excludes nonresponsive perpetual-veto
profiles. A formal definition is provided in Appendix~\ref{app:game-iii-domain}.

\textbf{Quantum implementation.} The proposer chooses a share $x$ and each responder is offered $\dfrac{1-x}{N-1}$. The implementation unit prepares
the GHZ state as in Eq.~\ref{GHZ}.
If all responders accept, the implementation unit applies $R_y(\theta_\nu(x))$ to the designated qubit and projects onto the original GHZ state. With $C_\nu=\beta+(1-\beta)\nu$ and $\lambda=\dfrac{N}{\sqrt{1-\delta}}$,
\[
  p_{\nu,N}(x)=\dfrac{1}{(1+C_\nu\lambda x)^2}.
\]
If any responder rejects, the prescribed $X$ operation makes the GHZ projection probability zero.

\begin{theorem}[Unanimity filter]
\label{thm:unanimity-filter}
For every $N\geq3$, $\delta\in(0,1)$, and $\nu\in[0,1]$, there is a
unique agreement symmetric stationary subgame-perfect equilibrium in
the class described above. After every history, the proposer claims
$x^*(\nu)$ and offers each responder
\[
\frac{1-x^*(\nu)}{N-1}.
\]
Each responder accepts a proposal with proposer share $y$ if and only if
\[
\frac{1-y}{N-1}\geq\delta V^*(\nu),
\]
where
\[
V^*(\nu)=
\frac{1}
{N\left[(1-\delta)(1+C_\nu\lambda x^*(\nu))^2+\delta\right]}.
\]
The proposer share $x^*(\nu)$ is the unique solution of
\[
\frac{x}{2}-\frac{1}{2C_\nu\lambda}
=
\frac{\delta}
{N\left[(1-\delta)(1+C_\nu\lambda x)^2+\delta\right]}.
\]
It satisfies
\[
x^*(0)=1-\frac{(N-1)\delta}{N},
\qquad
x^*(1)=\frac{1}{N},
\]
and $\dfrac{\dd x^*(\nu)}{\dd\nu}<0$.
\end{theorem}

\paragraph{Equilibrium logic.}
Write $C=C_\nu$ and $p_C(x)=(1+C\lambda x)^{-2}$. Under uniform recognition and symmetric stationary play, each player's expected share conditional on successful implementation is $1/N$. The common continuation value is therefore
\[
  V_C(x)
  =\frac{p_C(x)}{N[1-\delta+\delta p_C(x)]}
  =\frac{1}{N[(1-\delta)(1+C\lambda x)^2+\delta]}.
\]
At equilibrium,
$V^*(\nu)=V_{C_\nu}(x^*(\nu))$. A responder accepts when $(1-x)/(N-1)\geq\delta V_C(x)$. Holding $z=\delta V_C(x)$ fixed, the proposer's payoff from an accepted share $y$ is $z+p_C(y)(y-z)$, whose unique maximizer is $y=2z+1/(C\lambda)$. Substituting the stationary continuation value gives the equation in Theorem~\ref{thm:unanimity-filter}. The left-hand side minus the right-hand side is strictly increasing in both $x$ and $C$, which gives a unique root and implies that the root decreases as $C_\nu$, and hence $\nu$, increases. A veto remains binding at the classical protocol level; its $X$-operation representation is an additional ideal-circuit consistency check.

The complete proof of Theorem~\ref{thm:unanimity-filter}, including the
equilibrium refinement, calibration, responder and proposer optimality, and
uniqueness within the agreement class, is provided in Appendix~\ref{app:game-iii}.

\section{Cross-Game Comparison}
Table~\ref{tab:comparison} summarizes the unified pattern. The mechanisms differ in game form and quantum test, but share the same design logic: classical choices remain available, while the implementation filter makes unequal allocations less attractive in equilibrium.

\begin{table*}[t]
\centering
\small
\begin{tabular}{p{0.16\textwidth}p{0.24\textwidth}p{0.23\textwidth}p{0.25\textwidth}}
\toprule
Game & Classical benchmark & Quantum/filter object & Equilibrium comparative static \\
\midrule
Dictator allocation & Dictator keeps all: $(1,0)$. & Bell-parity filter with $P_\nu(t)=\dfrac{1-\nu}{2}+\nu t$. & $\nu=0$ gives $(1,0)$; increasing $\nu$ raises recipient share; $\nu=1$ gives $(\dfrac{1}{2},\dfrac{1}{2})$. \\
Alternating offers & Rubinstein proposer share $\dfrac{1}{1+\delta}$. & Two-qubit projection after accepted offers. & Proposer share decreases from $\dfrac{1}{1+\delta}$ to $\dfrac{1}{2}$ as $\nu$ increases. \\
$N$-player unanimity & Baron--Ferejohn unanimity share $1-\dfrac{(N-1)\delta}{N}$. & GHZ verification after unanimous acceptance; veto implies zero pass probability. & Proposer share decreases from $x^{BF}$ to $\dfrac{1}{N}$ as $\nu$ increases. \\
\bottomrule
\end{tabular}
\caption{A single norm-filter pattern across three bargaining and allocation games.}
\label{tab:comparison}
\end{table*}

For illustration, when $N=5$ and $\delta=0.8$, the unanimity model moves from the classical allocation $(0.36,0.16,0.16,0.16,0.16)$ at $\nu=0$ to the equal split $(0.20,0.20,0.20,0.20,0.20)$ at $\nu=1$.

{\color{EditMark}
\section{Constructive Generalization}
\label{sec:generalization}
The implementation filter can target arbitrary public allocations under
sufficient conditions, including in games with nonlinear utilities and
majority voting. Consider a finite-state bargaining protocol with compact
offer sets, known bounded continuous nonnegative terminal utilities,
discount factors $\delta_i<1$, and automatic or monotone approval. Rejection
and filter failure share the same fixed, offer- and vote-independent
continuation, with zero payoff on exit. Approval and a pass are both
required for implementation.

In state $s$, choose a feasible target $a_s^\star$ and target pass
probability $q_s\in(0,1]$. Let $m_i(s)$ be the target utility minus discounted
continuation under target play. Let $\mathcal C$ include every possible
proposer and a winning coalition in each state. For every $i\in\mathcal C$
and state $s$, require $m_i(s)>0$ and bound off-target utility gains by
$L_i(s)D_s(a)$, where $D_s(a)$ is a
continuous distance that vanishes only at the target. If
\[
 \begin{aligned}
 p_s(a)&=q_s e^{-\kappa_s D_s(a)},\\
 \kappa_s&\ge\max_{i\in\mathcal C} L_i(s)/m_i(s),\qquad \kappa_s>0,
 \end{aligned}
\]
the target is the unique offer in every responsive stationary Markov
equilibrium, and such an equilibrium exists. Responsiveness means
voting yes exactly when the offer yields at least the discounted
continuation value. Appendix~\ref{app:general-filter-proof} gives the general certificate and proof.

For linear shares on the full simplex, let $w$ be any strictly positive
entitlement vector summing to one. Taking $q_s=1$, $D_s(a)=\|a-w\|_\infty$
and $\kappa_s\ge\max_i 1/[(1-\delta_i)w_i]$ implements $w$ immediately,
so total surplus is one. This is a fixed-target pass law. The
calibrated paths in $\nu$ and the circuit realizations above are results
for the three original filters.
}

\section{Component-Level Quantum Validation}
\label{sec:hardware}

\paragraph{IBM hardware validation.}
The hardware experiments validate the quantum implementation-filter components of the proposed mechanisms. We use the final 4000-shot IBM runs on \texttt{ibm\_marrakesh}. For Game II, we implemented the two-qubit projection filter used in the alternating-offers model: the proposer selects a classical offer $x$, the responder either accepts or vetoes, and accepted offers are passed through the two-qubit implementation test. The acceptance grid contains 9 circuits with $\delta=0.8$, $\beta_\delta=0.9923281053$, $\nu\in\{0,0.5,1\}$, and $x\in\{0.5,0.6,0.7\}$. The measured acceptance probabilities ranged from $0.0565$ to $0.10475$, compared with the theoretical range $0.05861$ to $0.10243$. The maximum and mean absolute errors were $0.00684$ and $0.00315$, respectively. The measured acceptance probability decreased monotonically both in $x$ for each fixed $\nu$ and in $\nu$ for each fixed $x$. Shot-level binomial standard errors, computed as $\sqrt{\hat p(1-\hat p)/4000}$, ranged from $0.00365$ to $0.00484$ for the acceptance circuits. The hard-veto diagnostic is slightly noisier but remains fairly stable: in the ideal model veto implies zero pass probability, while the IBM measurements produce veto leakage of approximately $0.021$--$0.0245$, with shot-level standard errors around $0.0023$--$0.0024$.

\begin{figure}[t]
\centering
\includegraphics[width=\linewidth]{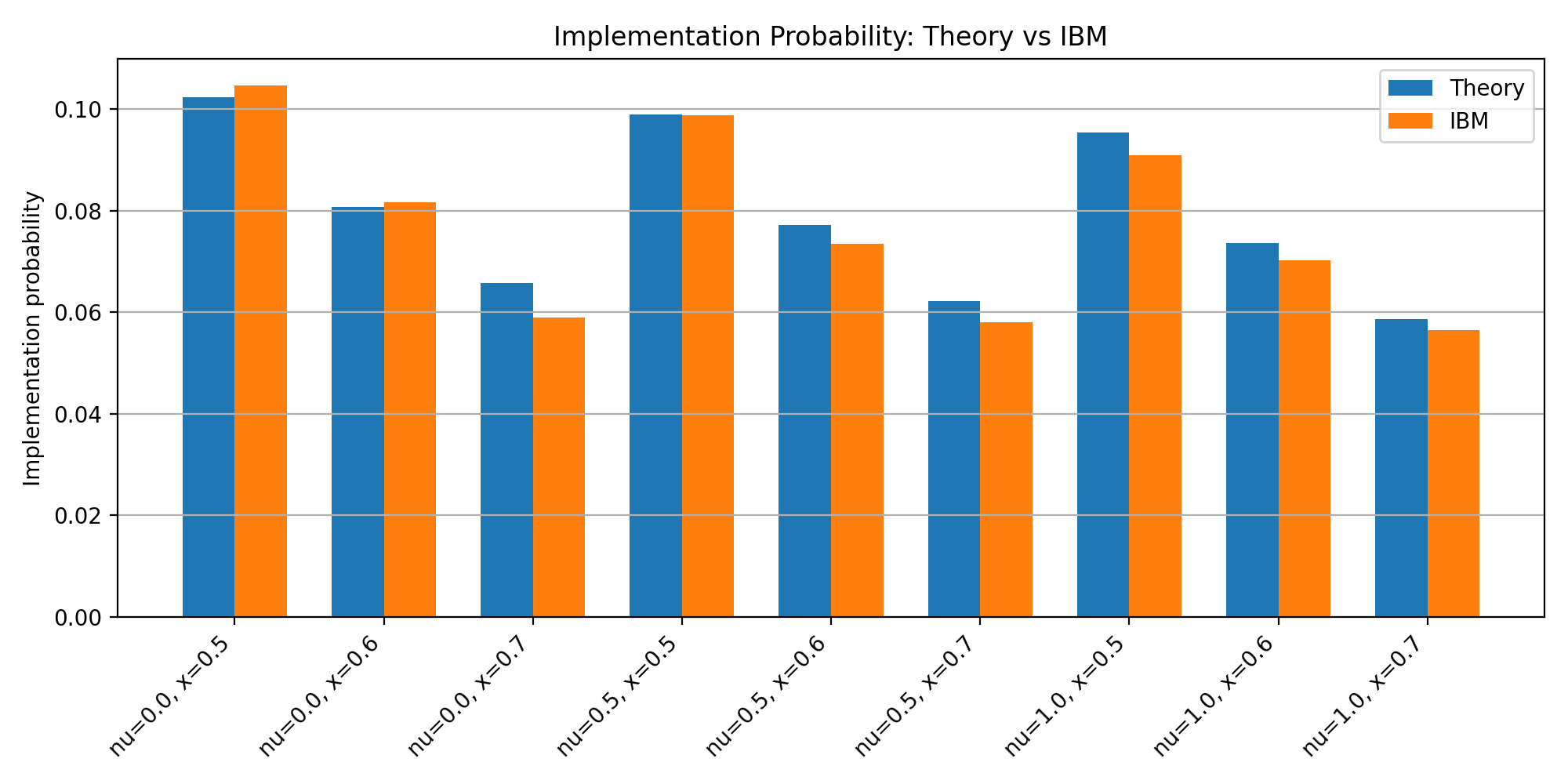}
\caption{Two-qubit implementation-filter validation for Game II. Theory and IBM accept frequencies are compared for $\nu\in\{0,0.5,1\}$ and $x\in\{0.5,0.6,0.7\}$ on \texttt{ibm\_marrakesh} with 4000 shots per circuit.}
\label{fig:ao-ibm}
\end{figure}

For Game III, we implemented the GHZ-filter component of the $N$-player unanimity model with $N=5$ and $\delta=0.8$. 
We ran this GHZ component on \texttt{ibm\_marrakesh} with 4000 shots per circuit, $\beta=0.4140866625$, and $\nu\in\{0,0.25,0.5,0.75,1\}$. The measured acceptance probabilities ranged from $0.083$ to $0.1195$, compared with the theoretical range $0.09549$ to $0.140625$. The maximum and mean absolute errors were $0.02263$ and $0.01315$, respectively. The hardware results broadly follow the predicted decline in implementation probability as filter strength increases, with one small local reversal between $\nu=0$ and $\nu=0.25$ that is consistent with shot-level and hardware noise. In the GHZ veto diagnostic, measured leakage remains small, between $0.0015$ and $0.00675$, with shot-level standard errors between $0.00061$ and $0.00129$.

\begin{figure}[t]
\centering
\includegraphics[width=\linewidth]{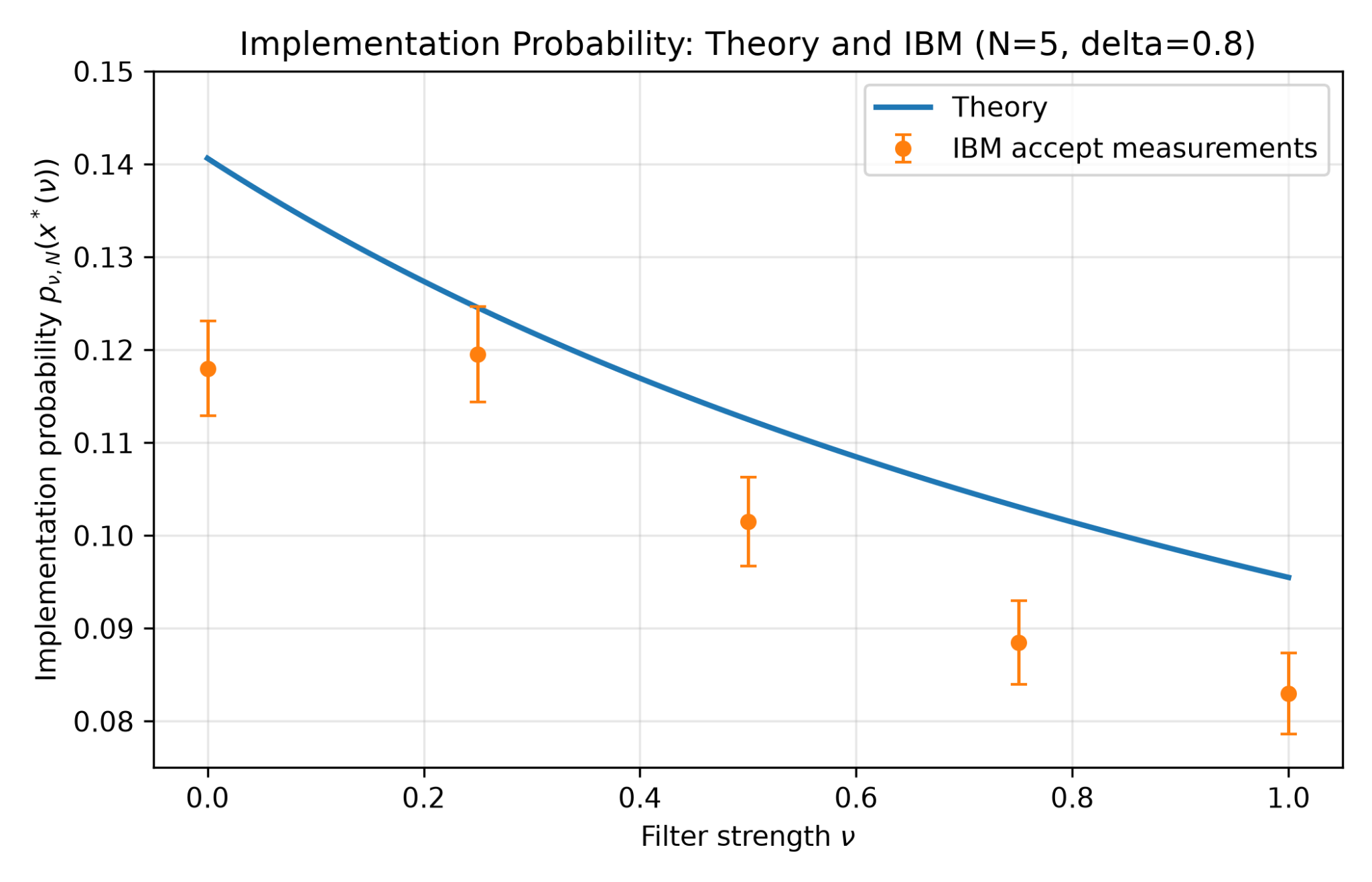}
\caption{GHZ-filter validation for Game III at $N=5$ and $\delta=0.8$. The curve gives the theoretical GHZ pass probability at $x^*(\nu)$; markers are IBM frequencies from \texttt{ibm\_marrakesh} with 4000 shots.}
\label{fig:ghz-ibm}
\end{figure}

\begin{figure}[t]
\centering
\includegraphics[width=\linewidth]{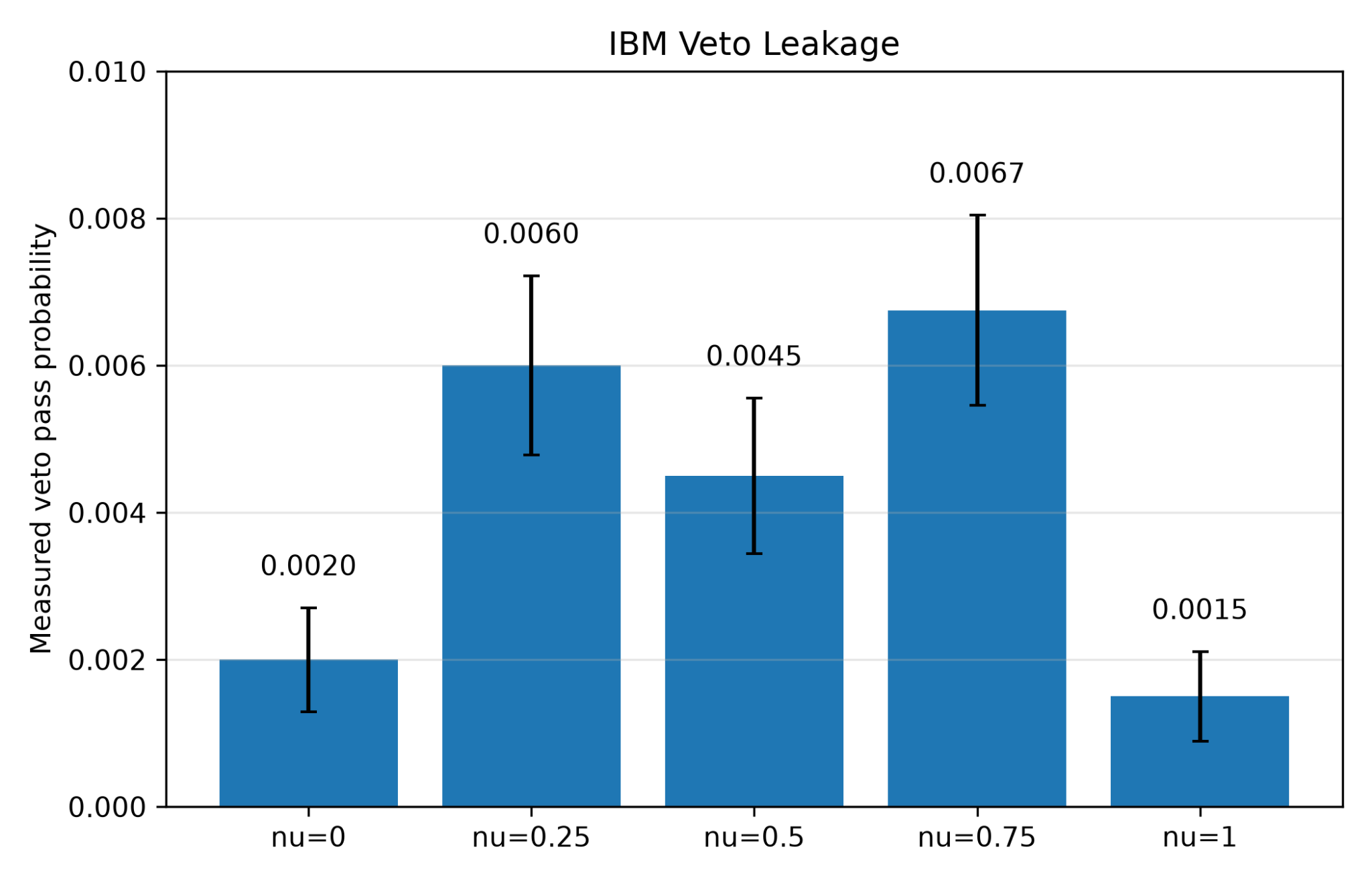}
\caption{Hard-veto diagnostic for the GHZ-filter component. In the ideal model, veto implies zero pass probability. On IBM hardware, small nonzero pass frequencies reflect noise; leakage remains below $0.007$ across all tested values of $\nu$.}
\label{fig:ghz-veto-leakage}
\end{figure}

{\color{EditMark}
Figures~\ref{fig:ao-ibm}--\ref{fig:ghz-veto-leakage} test circuit components.
Agreement in pass probabilities supports component fidelity. Incentive
robustness depends on the full pass function and continuation values.
For terminal payoffs in $[0,M_i]$, a uniform conditional pass-probability
error of at most $\varepsilon$, including off-path offers, bounds any
unilateral deviation gain from an ideal subgame-perfect equilibrium
by $2\varepsilon M_i/(1-\delta_i)$ in every continuation subgame,
holding information, continuation, and binding approval fixed.
The finite IBM grid cannot establish the uniform premise.
Appendix~\ref{app:general-filter-proof} proves the bound.
}

\paragraph{Bell and GHZ parity checks.}
Separately from the IBM hardware demonstrations, the mechanisms can be supplemented with Bell or GHZ audit rounds that test whether the shared entangled resource has been tampered with. In the two-qubit models, randomly selected audit rounds can use Bell/CHSH settings: a violation of the classical bound, $S_{\mathrm{obs}}>2$, certifies nonclassical correlations under the usual Bell-test assumptions. The two games use different parameter conventions. In Game I, $\nu=\sin(2\lambda)$ and
\[
  S_{\max}^{\mathrm{I}}=2\sqrt{1+\nu^2}.
\]
In Game II, $\nu=\sin^2(2\alpha_\nu)$ and
\[
  S_{\max}^{\mathrm{II}}=2\sqrt{1+\nu}.
\]
The derivation and inverse calibration formulas are provided in Appendix~\ref{app:chsh}. In the unanimity model, the analogous audit is a GHZ verification test, which checks coherent overlap with $\ket{\mathrm{GHZ}_N}$ rather than merely checking whether all measured bits are equal. Thus, Bell and GHZ verification rounds can provide statistical evidence that
selected properties of the entangled resource deviate from their intended
values under the stated sampling, trust, and independence assumptions. They do
not certify the full implementation or guarantee detection of interventions
that preserve the tested statistics.

\section{Discussion and Limitations}
\label{sec:discussion}

The mechanisms are institutional designs for norm-aligned bargaining rather than behavioral models of human morality. Entanglement does not create ethical preferences. Instead, the filter preserves agents' primitive utilities and classical bargaining actions within the stated domains while reshaping expected incentives through implementation reliability.

Because the filter operates at the protocol level, it can govern heterogeneous
or black-box agents without access to their training procedures or internal policies.
This makes it suitable for multiagent systems in which institutional guarantees
must remain stable as agent implementations change.

The framework deliberately separates the strategic mechanism from its physical realization. A trusted classical randomizer implementing the same $p_\nu(a)$ would induce the same expected payoffs and equilibria. The quantum realization contributes a complementary trust model: entangled resources support distributed execution and partial physical auditing through Bell or multipartite verification rounds. These audits provide evidence about the quantum resource, while trusted execution or cryptographic attestation can protect the mapping from classical messages to circuit operations. Classical cryptographic implementations remain valid alternatives under different trust assumptions.

The three games provide constructive demonstrations across static, bilateral, and multilateral bargaining. Their functional forms are calibrated for tractability and the desired equilibrium endpoints. The setting $\nu=0$ reproduces the classical equilibrium allocation, while larger values progressively reduce proposer advantage and reach equality. Because implementation risk can generate delay and discounted-surplus costs, the framework makes explicit a fairness--efficiency tradeoff that can guide future mechanism design. In Games II and III, the filter specifically disciplines proposer advantage, with equality emerging along the self-interested equilibrium path. The parameter $\nu$ should therefore be interpreted as a normalized institutional control parameter rather than a uniform physical entanglement measure across all games.

{\color{EditMark}
In Games II--III, with the first attempt at time zero and equilibrium
pass probability $q=p_\nu(x^*(\nu))$, total discounted surplus and
expected attempts are
\[
 W=\frac{q}{1-\delta+\delta q},\qquad \E[\tau]=1/q.
\]
For Game III with $N=5$ and $\delta=0.8$, increasing $\nu$ from $0$ to $1$
reduces $W$ from $0.45$ to $0.34549$ and raises expected attempts
from $7.11$ to $10.47$. Calibration at $\nu=0$ recovers the classical
allocation; discounted surplus is already below the classical
benchmark. Symmetric recognition equalizes ex ante payoffs, so the
fairness change concerns realized allocations.
}

The IBM experiments provide component-level evidence that the proposed pass-probability structures can be realized on current quantum hardware. Noise and veto leakage identify concrete targets for error mitigation and robust mechanism design. {\color{EditMark}Consent is enforced by requiring classical approval as well as a circuit pass.} An important next step is to evaluate equilibrium robustness under measured pass functions and study the behavior of learned, boundedly rational, and human-facing agents.

Equality is the focal objective studied here, but the same design principle can support targets based on need, contribution, priority, proportionality, or legal constraints through an appropriately recalibrated filter. The central contribution is therefore the implementation-filter primitive $p_\nu(a)$, together with calibrated equilibrium constructions for three bargaining environments and an entanglement-based realization that adds distributed execution and partial physical auditability.

\par{\bf Acknowledgments}
This research
has been partially supported by the Israel Science Foundation under
grant 2544/24.


\bibliography{aaai27_extended_references}

\clearpage
\appendix
\section*{Technical Appendix}

\counterwithin{equation}{section}
\counterwithin{theorem}{section}
\counterwithin{proposition}{section}
\counterwithin{lemma}{section}
\counterwithin{definition}{section}
\counterwithin{remark}{section}

\section{A General Equilibrium Single-Crossing Principle}
\label{app:single-crossing}

The comparative statics in the bargaining models are governed by the full
stationary equilibrium condition, rather than by the pointwise slope of the
implementation probability alone. The following proposition records the
principle used below.

This section proves Proposition~\ref{prop:norm-filter-principle} from the
main text.

The proof uses the maintained assumptions that $F$ is continuously differentiable on an open neighborhood of the equilibrium graph, that the equilibrium root is interior for interior values of $\nu$, and that $C'(\nu)>0$. The condition $F_x>0$ makes the equilibrium equation locally invertible in the allocation variable, while the sign of $F_C C'(\nu)$ determines the direction in which the equilibrium moves as the institutional parameter changes. Uniqueness then ensures that these local comparisons describe the same equilibrium branch throughout the parameter range. At parameter endpoints, the derivative statements are understood one-sidedly.

\begin{proof}[Proof of Proposition~\ref{prop:norm-filter-principle}]
Uniqueness identifies a single equilibrium branch. Since $F$ is continuously differentiable and $F_x>0$, the implicit-function theorem applies at every interior point of that branch. Differentiating $F(C(\nu),x^*(\nu))=0$ gives the displayed formula. Since $F_C>0$, $C'(\nu)>0$, and $F_x>0$, its numerator and denominator are positive, so the derivative is negative. The endpoint conclusions follow from the corresponding one-sided argument.
\end{proof}

\begin{remark}
The proposition does not require
$-\partial p_C(x)/\partial x$ to increase pointwise in $C$. In particular,
for the unanimity filter
$p_C(x)=(1+C\lambda x)^{-2}$, the derivative of
$-p_{C,x}(x)$ with respect to $C$ can change sign. What matters is the
single-crossing property of the complete equilibrium equation.
\end{remark}

\section{Proofs for Game I: Dictator Allocation}
\label{app:game-i}

This section proves Theorem~\ref{thm:dictator-filter} and then gives the
parallel full-domain extension referenced in the main text.

\subsection{Main proposal domain and offer-space expressiveness}
\label{app:game-i-domain}

The main formulation restricts attention to proposals in which the dictator
keeps at least one half of the unit surplus. Thus
\[
  x_D\in\left[\frac12,1\right],
  \qquad
  x_R=1-x_D.
\]
This domain contains the complete equilibrium path from $(1,0)$
to equal division. The recipient is passive, so the game remains a dictator
game: the restriction concerns only the family of feasible proposals.

Let
\[
  t=\frac{1+\cos\theta}{2}\in[0,1],
  \qquad
  g(t)=t^2-\frac12t^3,
\]
and define
\[
  x_R(t)=g(t),
  \qquad
  x_D(t)=1-g(t).
\]

Thus $t$ serves as a one-dimensional coordinate for the proposed division. The next proposition verifies that every allocation in the stated domain is represented once.

\begin{proposition}[Expressiveness on the main dictator domain]
\label{prop:dictator-main-domain}
For every allocation satisfying
\[
  x_D\in\left[\frac12,1\right],
  \qquad
  x_R=1-x_D,
\]
there is a unique $t\in[0,1]$, and hence a unique
$\theta=\arccos(2t-1)\in[0,\pi]$, that implements it.
\end{proposition}

\begin{proof}
It is enough to show that $g$ maps $[0,1]$ bijectively onto the set of feasible recipient shares $[0,1/2]$.

We have
\[
  g(0)=0,
  \qquad
  g(1)=\frac12,
\]
and
\[
  g'(t)=2t-\frac32t^2
  =t\left(2-\frac32t\right)>0
\]
for every $t\in(0,1]$. Hence $g$ is a continuous bijection from
$[0,1]$ onto $[0,1/2]$. The stated correspondence follows from
$\cos\theta=2t-1$.

Continuity together with the endpoint values gives the full range, while strict monotonicity rules out two distinct parameters implementing the same recipient share. Since cosine is one-to-one on $[0,\pi]$, uniqueness of $t$ also gives uniqueness of the corresponding angle.
\end{proof}

\subsection{Bell-parity implementation probability}
\label{app:game-i-probability}

The implementation unit prepares the state
\[
\begin{gathered}
  \ket{\psi_\lambda}
  =\cos\lambda\ket{00}+\sin\lambda\ket{11},
  \\ \lambda\in\left[0,\frac\pi4\right],
  \qquad \nu=\sin(2\lambda).
\end{gathered}
\]
The implementation unit applies
$R_z(\theta)$ to the first qubit as specified by the dictator’s classical angle, after which both
qubits are measured in the $X$ basis. The proposal is implemented when the
measurement parity is positive.

\begin{lemma}[Bell-parity pass probability]
\label{lem:dictator-pass-probability}
The implementation probability is
\[
  P_\nu(\theta)=\frac{1+\nu\cos\theta}{2}.
\]
Equivalently,
\[
  P_\nu(t)=\frac{1-\nu}{2}+\nu t.
\]
\end{lemma}

This calculation uses the standard relation between the expectation of a binary observable and the probability of its positive outcome. The state determines the strength of the parity correlation, while the dictator's classical angle determines its sign and magnitude through the phase rotation.

\begin{proof}
The product of the two $X$-basis measurement outcomes is the eigenvalue of the parity observable $X\otimes X$. Positive parity is therefore its $+1$ outcome.

After the phase rotation, the expectation of the parity observable is
\[
  \langle X\otimes X\rangle_\theta
  =\sin(2\lambda)\cos\theta
  =\nu\cos\theta.
\]

The phase rotation changes the relative phase of the two components, and their coherence contributes the factor $\cos\theta$. The final equality uses the definition $\nu=\sin(2\lambda)$.
For a $\{+1,-1\}$-valued observable, the probability of the positive outcome
is one half of one plus its expectation. Substituting
$\cos\theta=2t-1$ gives the second formula.
\end{proof}

\subsection{Equilibrium and comparative statics}
\label{app:game-i-equilibrium}

If the implementation test fails, no allocation is implemented and both players receive zero. Therefore the dictator maximizes
\[
  U_D(t;\nu)=P_\nu(t)x_D(t)
  =\left(\frac{1-\nu}{2}+\nu t\right)
   \left(1-t^2+\frac12t^3\right).
\]
Differentiation gives
\[
  \frac{\partial U_D}{\partial t}(t;\nu)
  =\frac{\nu A(t)+B(t)}{4},
\]
where
\[
  A(t)=8t^3-15t^2+4t+4,
  \qquad
  B(t)=3t^2-4t.
\]
On $[0,1]$,
\[
  A(t)=1+(1-t)(3+7t-8t^2)>0.
\]

Because $A(t)$ never changes sign, the first-order condition can be normalized without changing either its roots or its sign pattern. In the proof below, $h(t)$ denotes the right-hand side of the interior equilibrium equation stated in Theorem~\ref{thm:dictator-filter}.

The preceding derivations establish Theorem~\ref{thm:dictator-filter}.

The proof has three parts. It first identifies the optimizer at the two endpoint values of $\nu$. It then rewrites the interior first-order condition as a monotone scalar equation, which yields existence, uniqueness, and global optimality. Finally, it transfers monotonicity of the proposal parameter to the two allocation shares.

\begin{proof}[Proof of Theorem~\ref{thm:dictator-filter}]
At $\nu=0$,
\[
  \frac{\partial U_D}{\partial t}(t;0)
  =\frac{3t^2-4t}{4}<0
\]
for $t\in(0,1]$, so the unique maximizer is $t^*(0)=0$.

Thus the objective strictly decreases as one moves to the right of the lower endpoint, which also excludes any other maximizer.

At $\nu=1$,
\[
  \frac{\partial U_D}{\partial t}(t;1)
  =1-3t^2+2t^3
  =(1-t)^2(1+2t),
\]
which is positive for $t<1$ and zero only at $t=1$. Thus
$t^*(1)=1$.

Here the objective strictly increases throughout $[0,1)$, so the upper endpoint is the unique maximizer.

For $\nu\in(0,1)$, the first-order condition is equivalent to
$\nu=h(t)$. We have $h(0)=0$, $h(1)=1$, and
\[
  h'(t)
  =\frac{8(1-t)(2-t+5t^2-3t^3)}
  {(8t^3-15t^2+4t+4)^2}>0
\]
for $t\in[0,1)$. Positivity follows, for example, from
$2-t\geq1$ and $5-3t\geq2$. Hence $h$ is a continuous, strictly
increasing bijection of $[0,1]$. Also,
\[
  \frac{\partial U_D}{\partial t}(t;\nu)
  =\frac{A(t)}{4}\bigl(\nu-h(t)\bigr),
\]
so the derivative is positive below $h^{-1}(\nu)$ and negative above it.
The critical point is therefore the unique global maximizer.

This is a global conclusion because the derivative sign is determined on the entire feasible interval, rather than only near the critical point.

Finally, $t^*(\nu)=h^{-1}(\nu)$ is strictly increasing. Since $g$ is
strictly increasing, $x_R^*(\nu)=g(t^*(\nu))$ increases and
$x_D^*(\nu)=1-g(t^*(\nu))$ decreases.
\end{proof}

\subsection{Parallel extension to the full allocation domain}
\label{app:game-i-full-domain}

The same equilibrium result survives when every division of the unit surplus
is feasible. Let the dictator choose a signed angle
$\theta\in[-\pi,\pi]$, define
\[
  t(\theta)=\frac{1+\cos\theta}{2},
  \qquad
  g(t)=t^2-\frac12t^3,
\]
and use the allocation rule
\[
  (x_D(\theta),x_R(\theta))
  =
  \begin{cases}
    (1-g(t(\theta)),g(t(\theta))), & \theta\in[0,\pi],\\[1mm]
    (g(t(\theta)),1-g(t(\theta))), & \theta\in[-\pi,0).
  \end{cases}
\]
The equal split is assigned to $\theta=0$ on the nonnegative-angle branch; the negative-angle branch approaches it as $\theta$ approaches zero from below.

\begin{proposition}[Full-domain extension]
\label{prop:dictator-full-domain}
The signed-angle rule implements every allocation
\[
  (x_D,x_R)\in\{(x,1-x):x\in[0,1]\}
\]
exactly once. The unique equilibrium and all comparative statics are the same
as in Theorem~\ref{thm:dictator-filter}.
\end{proposition}

The proof treats feasibility and incentives separately. The two angle branches first cover the two halves of the allocation simplex. The payoff comparison then shows that enlarging the feasible domain does not create a new optimal action for the dictator.

\begin{proof}
Proposition~\ref{prop:dictator-main-domain} gives a bijection between
$t\in[0,1]$ and $g(t)\in[0,1/2]$. The nonnegative-angle branch therefore
covers $x_R\in[0,1/2]$, while the negative-angle branch covers
$x_R\in(1/2,1]$. The closures of the two branch images meet only at equality, which is assigned to $\theta=0$.

The half-open branch convention assigns $\theta=0$ to the nonnegative branch, so equality is counted only once.

For a fixed $t\in[0,1)$, the two branches generate the mirror allocations
\[
  (1-g(t),g(t))
  \quad\text{and}\quad
  (g(t),1-g(t)).
\]
Because the parity test depends only on $\cos\theta$, the two allocations have
the same pass probability $P_\nu(t)$. The difference between the dictator's
expected payoffs on the two branches is
\[
  P_\nu(t)\bigl(1-2g(t)\bigr)\geq0.
\]

The inequality follows from $P_\nu(t)\geq0$ and $g(t)\in[0,1/2]$.
It is strict whenever $t<1$ and $P_\nu(t)>0$. At the exceptional point
$(\nu,t)=(1,0)$, both branch payoffs are zero, while equality gives the
dictator payoff $1/2$. Hence a recipient-favoring branch action is never a
global maximizer. The optimization therefore reduces to the main-domain
problem already solved in Theorem~\ref{thm:dictator-filter}.

Thus enlarging the off-equilibrium proposal domain leaves the equilibrium branch, its endpoint allocations, and its comparative statics unchanged.
\end{proof}

\section{Proofs for Game II: Alternating Offers}
\label{app:game-ii}

This section proves Theorem~\ref{thm:alternating-filter}.

The argument proceeds from the physical implementation to the strategic equilibrium. We first derive the pass probability and the hard-veto property, then characterize stationary continuation values and responder acceptance. The remaining lemmas establish calibration, a unique stationary crossing, and global proposer optimality before the pieces are assembled in the theorem. Throughout Game II, the equilibrium class consists of pure role-stationary cutoff strategies, and the responder accepts at equality.

Fix $\delta\in(0,1)$ and define
\[
  \lambda_\delta=\frac{2}{\sqrt{1-\delta}},
  \qquad
  x^{\mathrm{Rub}}=\frac{1}{1+\delta},
\]
\[
  H_\delta(x)=1-\frac{1}{(1+\lambda_\delta x)^2}.
\]
For a fixed filter coefficient $C\in(0,1]$, write
\[
  p_C(x)=1-C H_\delta(x)
  =1-C+\frac{C}{(1+\lambda_\delta x)^2}.
\]
The equilibrium filter coefficient is
\[
  C_\nu=\beta_\delta+(1-\beta_\delta)\nu.
\]

Thus, as $\nu$ ranges from $0$ to $1$, the effective coefficient $C_\nu$ ranges from $\beta_\delta$ to $1$. It is therefore enough to establish the strategic results for an arbitrary $C\in[\beta_\delta,1]$ and substitute $C=C_\nu$ at the end.

\subsection{Projection-test probability}
\label{app:game-ii-probability}

The reference state is
\[
\begin{gathered}
  \ket{\psi_\nu}
  =\cos(\alpha_\nu)\ket{00}
   +\sin(\alpha_\nu)\ket{11},
  \\ \alpha_\nu\in\left[0,\frac\pi4\right],
  \qquad \nu=\sin^2(2\alpha_\nu).
\end{gathered}
\]
Given an offer $x$, choose $\theta(x)$ so that
\[
  \cos\frac{\theta(x)}{2}
  =\frac{1}{1+\lambda_\delta x},
\]
and based on the proposer's specification, the implementation unit applies
\[
  U_\delta(x)
  =\exp\left[
    -\frac{i\theta(x)}{2}
    \left(
      \sqrt{\beta_\delta}\,\sigma_y
      +\sqrt{1-\beta_\delta}\,\sigma_z
    \right)
  \right].
\]

The pass event is the projection of the post-operation state back onto the reference state $\ket{\psi_\nu}$. Its probability is therefore the squared modulus of the corresponding overlap.

\begin{lemma}[Two-qubit projection probability]
\label{lem:alternating-projection}
Conditional on responder acceptance, the implementation probability is
\[
  p_\nu(x)
  =1-C_\nu
  \left(1-\frac{1}{(1+\lambda_\delta x)^2}\right),
\]
where
\[
  C_\nu=\beta_\delta+(1-\beta_\delta)\nu.
\]
\end{lemma}

The projection probability is obtained from a single overlap with the reference state. Writing the rotation in terms of its cosine and sine components isolates the part that preserves the reference state from the part whose contribution depends on the state's correlation parameter.

\begin{proof}
Write $c=\cos(\theta/2)$ and $s=\sin(\theta/2)$. Since
\[
  U_\delta(x)
  =cI-is\left(
      \sqrt{\beta_\delta}\,\sigma_y
      +\sqrt{1-\beta_\delta}\,\sigma_z
    \right),
\]
the overlap with the reference state is
\[
  \bra{\psi_\nu}(U_\delta(x)\otimes I)\ket{\psi_\nu}
  =c-is\sqrt{1-\beta_\delta}\cos(2\alpha_\nu).
\]

The identity component contributes the real term $c$. The $\sigma_y$ component has zero expectation in the reference state, while the $\sigma_z$ component contributes $\cos(2\alpha_\nu)$. Since the two displayed terms are respectively real and purely imaginary, taking the squared modulus gives the sum of their squares.
Therefore
\[
  p_\nu(x)
  =c^2+s^2(1-\beta_\delta)\cos^2(2\alpha_\nu).
\]
Using $\cos^2(2\alpha_\nu)=1-\nu$ and
$s^2=1-(1+\lambda_\delta x)^{-2}$ gives the result.

Hence the offer enters the implementation probability only through $s^2=H_\delta(x)$, while the entanglement parameter enters only through the coefficient $C_\nu$. This reduction allows the remainder of the proof to work directly with $p_C(x)$.
\end{proof}

\subsection{Hard veto}
\label{app:game-ii-veto}

\begin{lemma}[Hard veto in Game II]
\label{lem:alternating-hard-veto}
If the responder vetoes, the implementation probability is zero.
\end{lemma}

It is enough to show that the vetoed state has zero overlap with the reference state. The cancellation below is exact and therefore establishes the ideal hard-veto property independently of the offer value.

\begin{proof}
A veto message causes the implementation unit to apply $X$ to the responder qubit. The relevant amplitude is
\[
  \bra{\psi_\nu}(U_\delta(x)\otimes X)\ket{\psi_\nu}.
\]
Only cross terms can contribute. The diagonal parts of $U_\delta(x)$ do not
contribute, while the off-diagonal entries generated by $\sigma_y$ are
antisymmetric:
\[
  \bra{0}U_\delta(x)\ket{1}
  +\bra{1}U_\delta(x)\ket{0}=0.
\]

The two surviving cross terms have the same state weight $\cos(\alpha_\nu)\sin(\alpha_\nu)$ and cancel exactly. The cancellation holds for every offer and every value of $\nu$.
Hence the amplitude, and therefore the pass probability, is zero.
\end{proof}

\subsection{Continuation values and responder acceptance}
\label{app:game-ii-continuation}

Let
\[
  q=p_C(x),
  \qquad
  r=1-q.
\]
Here $q$ is the probability that an accepted offer is implemented and $r$ is the probability that its implementation test fails. After a failure, bargaining continues in the next discounted round with the proposer and responder roles reversed. This gives the two continuation equations below.

In a stationary profile with accepted proposer share $x$, the proposer and
responder continuation values satisfy
\[
  V_P=qx+r\delta V_R,
  \qquad
  V_R=q(1-x)+r\delta V_P.
\]
Solving gives
\begin{align*}
  V_P(x,C)
  &=\frac{q[x+r\delta(1-x)]}{1-r^2\delta^2},\\
  V_R(x,C)
  &=\frac{q[(1-x)+r\delta x]}{1-r^2\delta^2}.
\end{align*}

Because $r\delta<1$, the denominator is strictly positive. The stationary continuation system therefore has a unique solution for every admissible $x$ and $C$.

The responder accepts if
\[
  q(1-x)+r\delta V_P\geq\delta V_P,
\]
which, because $q>0$, is equivalent to
\[
  1-x\geq\delta V_P.
\]

The factor $q$ cancels because the failure branch following acceptance and the continuation following a veto lead to the same next-period value. Acceptance therefore depends only on whether the responder's current share covers that discounted continuation value.

\begin{lemma}[Acceptance on the equilibrium interval]
\label{lem:alternating-acceptance}
Every offer
\[
  x\in\left[\frac12,\frac{1}{1+\delta}\right]
\]
satisfies the stationary acceptance condition.
\end{lemma}

The proof compares the responder's current share with the discounted value of becoming the next proposer. The Rubinstein upper bound supplies the only allocation inequality needed; the remaining terms are nonnegative because both failure probability and discounting lie in their stated ranges.

\begin{proof}
Since $1-r^2\delta^2>0$,
\begin{align*}
 &(1-r^2\delta^2)(1-x-\delta V_P)\\
 &\qquad=(1-x)(1-r\delta^2)-\delta qx.
\end{align*}
If $x\leq1/(1+\delta)$, then $1-x\geq\delta x$. Hence
\begin{align*}
  (1-x)(1-r\delta^2)-\delta qx
  &\geq\delta x(1-r\delta^2)-\delta(1-r)x\\
  &=\delta xr(1-\delta^2)\geq0.
\end{align*}

The right-hand side is nonnegative, so the acceptance inequality holds throughout the stated interval.
\end{proof}

\subsection{Calibration at the Rubinstein endpoint}
\label{app:game-ii-calibration}

Let
\[
  H_R=H_\delta(x^{\mathrm{Rub}}),
  \qquad
  H'_R=H'_\delta(x^{\mathrm{Rub}}).
\]
Define
\[
  \Phi_\delta(\beta)
  =(1-\beta H_R)(1-\beta^2H_R^2\delta^2)
  -\beta H'_R(1-\delta).
\]

This scalar equation calibrates the free circuit parameter. Its purpose is to place the stationary crossing at the classical Rubinstein share when $\nu=0$, rather than to fit an additional equilibrium parameter.

\begin{lemma}[Existence and uniqueness of $\beta_\delta$]
\label{lem:alternating-beta}
For every $\delta\in(0,1)$, there is a unique
$\beta_\delta\in(0,1)$ satisfying
\[
  \Phi_\delta(\beta_\delta)=0.
\]
\end{lemma}

Existence and uniqueness follow from a one-dimensional sign argument. Strict decrease of $\Phi_\delta$ permits at most one solution, while opposite signs at the two endpoints force that solution to lie in the open unit interval. The explicit polynomial decomposition is used only to verify the nontrivial sign at $\beta=1$ uniformly for every admissible discount factor.

\begin{proof}
We have $\Phi_\delta(0)=1$. Moreover,
\begin{align*}
  \Phi_\delta'(\beta)
  ={}&-H_R(1-\beta^2H_R^2\delta^2)\\
     &-2\beta H_R^2\delta^2(1-\beta H_R)
      -H'_R(1-\delta)<0
\end{align*}
for $\beta\in[0,1]$. It remains to verify
$\Phi_\delta(1)<0$.

The strict derivative sign follows because $H_R>0$, $H'_R>0$, and $1-\delta>0$. All remaining factors are nonnegative on $[0,1]$, while the first term is strictly negative throughout that interval.

Set $s=\sqrt{1-\delta}\in(0,1)$. Direct substitution gives
\[
  \Phi_\delta(1)
  =-
  \frac{s^6(s^2-2)^3R_7(s)}{(s^3-2s-2)^6},
\]
where
\[
  R_7(s)
  =4s^7-s^6-24s^5-2s^4+56s^3+20s^2-48s-32.
\]
The identity
\begin{align*}
  -R_7(s)={}&32(1-s)^7+272s(1-s)^6
  +940s^2(1-s)^5\\
  &+1684s^3(1-s)^4+1658s^4(1-s)^3\\
  &+886s^5(1-s)^2+243s^6(1-s)+27s^7
\end{align*}
shows that $R_7(s)<0$ on $[0,1]$. Since $(s^2-2)^3<0$ and the
denominator is positive, $\Phi_\delta(1)<0$. Continuity gives existence of a
root in $(0,1)$, and strict monotonicity gives uniqueness.
\end{proof}

The displayed expansion provides an analytic sign certificate and avoids any reliance on numerical evaluation.

The calibration equation is exactly the proposer's first-order condition at
$x=x^{\mathrm{Rub}}$ when $C=\beta_\delta$. Indeed, at that point
$r=\beta_\delta H_R$, and
\[
  x^{\mathrm{Rub}}-\delta V_R
  =\frac{1-\delta}{1-r^2\delta^2}.
\]
Thus
\[
  p_C(x)+p_C'(x)(x-\delta V_R)=0
\]
is equivalent to $\Phi_\delta(\beta_\delta)=0$.

The calibration therefore anchors the stationary first-order condition at $x^{\mathrm{Rub}}$ for $C=\beta_\delta$. The remaining arguments show that this stationary point is also unique and globally optimal.

\subsection{The stationary crossing equation}
\label{app:game-ii-crossing}

For fixed continuation value $z=\delta V_R$, the proposer payoff from an
accepted offer $y$ is
\[
  U(y;z,C)=z+p_C(y)(y-z).
\]

This expression has a direct interpretation. With probability $p_C(y)$ the proposer receives the proposed share $y$; otherwise the proposer receives the continuation value $z$. Writing the payoff in this form isolates the effect of changing the offer while holding continuation play fixed.
Since $p_C'(y)<0$, its first-order condition is
\[
  K(y,C)=z,
  \qquad
  K(y,C):=y+\frac{p_C(y)}{p_C'(y)}.
\]

Because $p_C'(y)<0$, the first-order condition can be rearranged without ambiguity. The quantity $K(y,C)$ is the continuation value for which the offer $y$ is stationary.
At a stationary equilibrium, $z=G(x,C)$, where
\[
  G(x,C):=\delta V_R(x,C).
\]
Hence the stationary crossing equation is
\[
  L(x,C):=K(x,C)-G(x,C)=0.
\]

In a stationary equilibrium, the same offer $x$ also determines the continuation value through the stationary recursion. The equation $L(x,C)=0$ is precisely the consistency condition between these two representations.

Let
\[
  a=1+\lambda_\delta x,
  \qquad
  d_C=\frac{1-C}{C}.
\]
Then
\[
  K(x,C)
  =\frac{a-2-d_C a^3}{2\lambda_\delta},
\]
so
\[
  K_x(x,C)=\frac{1-3d_C a^2}{2},
  \qquad
  K_C(x,C)=\frac{a^3}{2\lambda_\delta C^2}>0.
\]

Only the sign of $K_x$ requires an additional bound.

The next calibration inequality controls $K$ on the full proposal interval.

\begin{lemma}[Global calibration inequality]
\label{lem:alternating-global-calibration}
Let
\[
  a_1=1+\lambda_\delta,
  \qquad
  a_R=1+\lambda_\delta x^{\mathrm{Rub}},
\]
and
\[
  S_\delta=a_1^2+a_1a_R+a_R^2.
\]
Then
\[
  d_{\beta}:=\frac{1-\beta_\delta}{\beta_\delta}
  <\frac{1}{S_\delta}.
\]
Consequently,
\[
  3d_{\beta}a_R^2<1.
\]
\end{lemma}

This bound converts the endpoint calibration into a uniform derivative bound over the candidate equilibrium interval and an endpoint comparison for the remainder of the proposal interval. The proof first expresses $d_\beta$ through the calibration equation, then replaces the equilibrium denominator by a simpler strict lower bound. The remaining explicit factorization certifies the required inequality throughout the full range of $\delta$.

\begin{proof}
Again set $s=\sqrt{1-\delta}$. Let
\[
  h_R=H_\delta(x^{\mathrm{Rub}}),
  \qquad
  r_R=\beta_\delta h_R,
  \qquad
  \Delta=1-r_R^2\delta^2.
\]
The calibration equation gives
\[
  (1-\beta_\delta h_R)\Delta
  =\beta_\delta H'_R(1-\delta)
  =\frac{4\beta_\delta s}{a_R^3}.
\]
Dividing by $\beta_\delta$ and using
$h_R=1-a_R^{-2}$ yields
\[
  d_{\beta}
  =\frac{4s}{a_R^3\Delta}-\frac{1}{a_R^2}.
\]
Since $0<\beta_\delta<1$,
\[
  \Delta>\Delta_0:=1-h_R^2\delta^2.
\]
Therefore
\[
  d_{\beta}
  <\frac{4s}{a_R^3\Delta_0}-\frac{1}{a_R^2}
  =:U(s).
\]

This eliminates the unknown calibrated coefficient from the upper bound. It remains only to verify that the explicit function $U(s)$ lies below $1/S_\delta$ on the unit interval.
A direct simplification gives
\[
  1-S_\delta U(s)
  =\frac{2(1-s)^2(2-s^2)Q_{11}(s)}
  {(2+2s-s^3)^2D_2(s)D_3(s)},
\]
where
\begin{align*}
  D_2(s)&=s^4-4s^3-4s^2+8s+8,\\
  D_3(s)&=4+8s+2s^2-4s^3-s^4,
\end{align*}
and
\begin{align*}
  Q_{11}(s)={}&32(1-s)^{11}+576s(1-s)^{10}
  +4496s^2(1-s)^9\\
  &+20176s^3(1-s)^8+57864s^4(1-s)^7\\
  &+111092s^5(1-s)^6+144968s^6(1-s)^5\\
  &+127638s^7(1-s)^4+73634s^8(1-s)^3\\
  &+26291s^9(1-s)^2+5226s^{10}(1-s)+441s^{11}.
\end{align*}
Every term in $Q_{11}$ is nonnegative, and at least one is positive.
Furthermore, $2+2s-s^3>0$. Also,
\[
  D_2(s)\geq8+8s-8s^2>0,
\]
and
\[
  D_3(s)\geq4+8s-3s^2>0
\]
on $[0,1]$. Hence $1-S_\delta U(s)>0$, so
$d_{\beta}S_\delta<1$.

Finally, $a_1>a_R>0$, and therefore
$S_\delta>3a_R^2$. This implies $3d_{\beta}a_R^2<1$.

The first inequality supplies the endpoint comparison needed below, while its stated consequence supplies strict monotonicity of $K$ on the candidate equilibrium interval.
\end{proof}

\begin{lemma}[Monotonicity of $K$]
\label{lem:alternating-K}
For
\[
  x\in[0,x^{\mathrm{Rub}}],
  \qquad
  C\in[\beta_\delta,1],
\]
we have $K_x(x,C)>0$. Also, $K_C(x,C)>0$ for all
$x\in[0,1]$. Finally,
\[
  K(1,C)>K(x^{\mathrm{Rub}},C)
\]
for every $C\in[\beta_\delta,1]$.
\end{lemma}

The first conclusion guarantees that the proposer's first-order condition can cross a fixed continuation value at most once on the equilibrium interval. The second records how stronger filtering shifts that condition. The endpoint comparison will later control deviations to offers above the Rubinstein share.

\begin{proof}
For $x\leq x^{\mathrm{Rub}}$ and $C\geq\beta_\delta$,
\[
  d_C\leq d_{\beta},
  \qquad
  a\leq a_R.
\]
Lemma~\ref{lem:alternating-global-calibration} gives
$3d_C a^2<1$, so $K_x>0$. The formula for $K_C$ gives the second claim.

Thus $K(\cdot,C)$ is strictly increasing throughout $[0,x^{\mathrm{Rub}}]$.

For the final claim,
\begin{align*}
  &K(1,C)-K(x^{\mathrm{Rub}},C)\\
  &\quad=\frac{a_1-a_R}{2\lambda_\delta}
  \left[1-d_C(a_1^2+a_1a_R+a_R^2)\right].
\end{align*}
The bracket is strictly positive by
Lemma~\ref{lem:alternating-global-calibration}.
\end{proof}

We next establish the monotonicity of the responder continuation value on the
equilibrium interval. Using $q=1-r$, write
\begin{align*}
  V_R(x,r)
  &=\frac{(1-r)[(1-x)+r\delta x]}{1-r^2\delta^2}\\
  &=\frac{1-r}{2}
  \left[
    \frac{1}{1-r\delta}
    -\frac{2x-1}{1+r\delta}
  \right].
\end{align*}

This representation separates the direct effect of the proposed division from the effect of implementation failure. It makes it possible to sign both channels on the entire equilibrium interval.

\begin{lemma}[Monotonicity of $G$]
\label{lem:alternating-G}
For
\[
  x\in\left[\frac12,x^{\mathrm{Rub}}\right],
  \qquad
  C\in[\beta_\delta,1],
\]
we have
\[
  G_x(x,C)<0,
  \qquad
  G_C(x,C)<0.
\]
\end{lemma}

There are two effects to track. Increasing the proposer share directly lowers the responder's allocation, and it also raises the failure probability. Increasing the filter coefficient operates through the latter channel alone. The decomposition in the proof shows that both effects reduce the responder's discounted continuation value on the equilibrium interval.

\begin{proof}
Holding $r$ fixed,
\[
  V_{R,x}=-\frac{1-r}{1+r\delta}<0.
\]
Holding $x$ fixed,
\[
  V_{R,r}
  =-\frac{1-\delta}{2(1-r\delta)^2}
   +\frac{(2x-1)(1+\delta)}{2(1+r\delta)^2}.
\]
Because $x\leq1/(1+\delta)$,
\[
  2x-1\leq\frac{1-\delta}{1+\delta}.
\]
Therefore
\[
  V_{R,r}
  \leq\frac{1-\delta}{2}
  \left[
    \frac{1}{(1+r\delta)^2}
    -\frac{1}{(1-r\delta)^2}
  \right]<0.
\]
Now $r=CH_\delta(x)$, so
$r_x=CH'_\delta(x)>0$ and $r_C=H_\delta(x)>0$. Consequently,
\[
  G_x=\delta(V_{R,x}+V_{R,r}r_x)<0,
  \qquad
  G_C=\delta V_{R,r}r_C<0.
\]
\end{proof}

\subsection{Unique crossing, endpoint calibration, and monotonicity}
\label{app:game-ii-unique-crossing}

The preceding lemmas imply that $L$ increases strictly in both its arguments. The two calibrated endpoints will therefore bracket exactly one stationary crossing for every admissible value of $C$.

\begin{lemma}[Unique stationary crossing]
\label{lem:alternating-unique-crossing}
For every $C\in[\beta_\delta,1]$, there is a unique
\[
  x^*(C)\in
  \left[\frac12,x^{\mathrm{Rub}}\right]
\]
satisfying $L(x^*(C),C)=0$. Moreover,
\[
  x^*(\beta_\delta)=x^{\mathrm{Rub}},
  \qquad
  x^*(1)=\frac12,
\]
and $x^*(C)$ is strictly decreasing in $C$.
\end{lemma}

\begin{proof}
By Lemmas~\ref{lem:alternating-K} and~\ref{lem:alternating-G},
\[
  L_x=K_x-G_x>0,
  \qquad
  L_C=K_C-G_C>0
\]
on the equilibrium rectangle.

Consequently, each fixed-$C$ slice contains at most one root, and increasing $C$ shifts the entire crossing function upward pointwise.

The calibration equation gives
\[
  L(x^{\mathrm{Rub}},\beta_\delta)=0.
\]
At $C=1$, let $s=\sqrt{1-\delta}$. At $x=1/2$, symmetry gives
$V_P=V_R=V$ and
\[
  \delta V=\frac{1-s}{4}.
\]
Also,
\[
  K\left(\frac12,1\right)
  =\frac14-\frac{1}{2\lambda_\delta}
  =\frac{1-s}{4}.
\]
Hence $L(1/2,1)=0$.

Since $L_C>0$,
\[
  L\left(\frac12,C\right)\leq L\left(\frac12,1\right)=0
\]
and
\[
  L(x^{\mathrm{Rub}},C)
  \geq L(x^{\mathrm{Rub}},\beta_\delta)=0.
\]
Continuity gives a root in the interval, and $L_x>0$ makes it unique.
Implicit differentiation gives
\[
  \frac{\dd x^*(C)}{\dd C}
  =-\frac{L_C}{L_x}<0.
\]

Both numerator and denominator are strictly positive, so the root moves to the left as $C$ increases. Together with the two endpoint identities, this also places every root in the stated interval.
\end{proof}

\begin{lemma}[No stationary crossings outside the calibrated interval]
\label{lem:alternating-no-outside-crossings}
For every $C\in[\beta_\delta,1]$,
\[
L(x,C)<0\quad\text{for }0\le x<\frac12,
\]
and
\[
L(x,C)>0\quad\text{for }x^{\mathrm{Rub}}<x\le1.
\]
Consequently, the crossing identified in Lemma~\ref{lem:alternating-unique-crossing} is the unique stationary crossing on the full proposal domain $[0,1]$.
\end{lemma}
\begin{proof}
Write the responder value as a function of the proposal and the failure probability:
\[
\widetilde V_R(x,r)=\frac{(1-r)[(1-x)+r\delta x]}{1-r^2\delta^2}.
\]
The partial derivative with respect to the proposal is
\[
\widetilde V_{R,x}(x,r)=-\frac{1-r}{1+r\delta}<0.
\]
First, let $x<1/2$ and define
\[
r(x)=CH_\delta(x),\qquad r_{1/2}=CH_\delta(1/2).
\]
Since $H_\delta$ is strictly increasing, $r(x)<r_{1/2}$. Moreover,
\[
\widetilde V_{R,r}\left(\frac12,r\right)=-\frac{1-\delta}{2(1-r\delta)^2}<0.
\]
Therefore,
\[
\widetilde V_R(x,r(x))>\widetilde V_R\left(\frac12,r(x)\right)>\widetilde V_R\left(\frac12,r_{1/2}\right).
\]
Hence
\[
G(x,C)>G\left(\frac12,C\right).
\]
On the other hand, Lemma~\ref{lem:alternating-K} implies
\[
K(x,C)<K\left(\frac12,C\right).
\]
It follows that
\[
L(x,C)<L\left(\frac12,C\right)\le0,
\]
where the final inequality was established in Lemma~\ref{lem:alternating-unique-crossing}. Thus no stationary crossing lies below one half.

Now let $x>x^{\mathrm{Rub}}$ and define
\[
r=CH_\delta(x),\qquad r_R=\beta_\delta H_\delta(x^{\mathrm{Rub}}).
\]
Because $C\ge\beta_\delta$ and $H_\delta$ is strictly increasing, $r>r_R$. At the Rubinstein share,
\[
2x^{\mathrm{Rub}}-1=\frac{1-\delta}{1+\delta},
\]
and therefore
\[
\widetilde V_{R,r}(x^{\mathrm{Rub}},r)=\frac{1-\delta}{2}\left[\frac{1}{(1+r\delta)^2}-\frac{1}{(1-r\delta)^2}\right]<0.
\]
Together with $\widetilde V_{R,x}<0$, this gives
\[
\widetilde V_R(x,r)<\widetilde V_R(x^{\mathrm{Rub}},r)<\widetilde V_R(x^{\mathrm{Rub}},r_R).
\]
Consequently,
\[
G(x,C)<G(x^{\mathrm{Rub}},\beta_\delta)=K(x^{\mathrm{Rub}},\beta_\delta),
\]
where the equality follows from the calibration condition.

For the $K$ term, $K(\cdot,C)$ is concave on $[x^{\mathrm{Rub}},1]$ when $C<1$ and linear when $C=1$. Lemma~\ref{lem:alternating-K} gives
\[
K(1,C)>K(x^{\mathrm{Rub}},C).
\]
Concavity therefore implies
\[
K(x,C)>K(x^{\mathrm{Rub}},C)
\]
for every $x>x^{\mathrm{Rub}}$. Since $K_C>0$,
\[
K(x^{\mathrm{Rub}},C)\ge K(x^{\mathrm{Rub}},\beta_\delta).
\]
Combining the inequalities yields
\[
K(x,C)>K(x^{\mathrm{Rub}},\beta_\delta)=G(x^{\mathrm{Rub}},\beta_\delta)>G(x,C).
\]
Hence $L(x,C)>0$ for every $x>x^{\mathrm{Rub}}$. Thus no stationary crossing lies above the Rubinstein share.
\end{proof}

\subsection{Global proposer optimality}
\label{app:game-ii-global-optimality}

The crossing equation establishes a stationary point, but global optimality still requires ruling out other maxima, especially beyond $x^{\mathrm{Rub}}$, where monotonicity of $K$ was not asserted.

\begin{lemma}[Global proposer optimum at the stationary crossing]
\label{lem:alternating-global-optimum}
Fix $C\in[\beta_\delta,1]$ and let $x^*(C)$ be the crossing in
Lemma~\ref{lem:alternating-unique-crossing}. Holding
\[
  W=G(x^*(C),C)
\]
fixed, the payoff
\[
  U_W(y)=W+p_C(y)(y-W)
\]
is uniquely maximized at $y=x^*(C)$ over the full proposal interval
$[0,1]$.
\end{lemma}

\begin{proof}
The derivative can be written as
\[
  U_W'(y)=p_C'(y)[K(y,C)-W].
\]
Since $p_C'<0$, its sign is opposite to that of $K-W$. By definition,
$K(x^*,C)=W$. Lemma~\ref{lem:alternating-K} implies that $K$ is strictly
increasing on $[0,x^{\mathrm{Rub}}]$. Hence $U_W'>0$ below $x^*$ and
$U_W'<0$ on $(x^*,x^{\mathrm{Rub}}]$.

Hence $x^*$ is the unique maximizer on $[0,x^{\mathrm{Rub}}]$.

For $C<1$,
\[
  K_{xx}(y,C)
  =-3d_C\lambda_\delta(1+\lambda_\delta y)<0,
\]
so $K$ is concave; for $C=1$, it is linear. A concave function attains its
minimum over $[x^{\mathrm{Rub}},1]$ at an endpoint. By
Lemma~\ref{lem:alternating-K},
\[
  K(1,C)>K(x^{\mathrm{Rub}},C)>K(x^*,C)=W
\]
whenever $x^*<x^{\mathrm{Rub}}$. When $x^*=x^{\mathrm{Rub}}$, the same
argument gives strict inequality for every $y>x^{\mathrm{Rub}}$.
Thus $U_W'<0$ throughout $(x^{\mathrm{Rub}},1]$. The objective increases
up to $x^*$ and decreases thereafter.
\end{proof}

The next lemma excludes a second stationary equilibrium at the responder's
acceptance boundary.

Such a candidate need not satisfy the interior crossing equation: a binding responder cutoff could, in principle, create a constrained proposer optimum. The following argument rules out this remaining possibility.

\begin{lemma}[No acceptance-boundary equilibrium]
\label{lem:alternating-no-boundary}
Within stationary cutoff strategies, an on-path offer that leaves the responder
exactly indifferent cannot be a proposer optimum for any
$C\in[\beta_\delta,1]$.
\end{lemma}

\begin{proof}
Suppose an accepted stationary offer $x$ satisfies
\[
  1-x=\delta V_P.
\]
The responder continuation equation then gives
\[
  V_R=1-x.
\]
Write
\[
  r=1-p_C(x).
\]
Combining the boundary condition with the proposer continuation equation yields
\[
  x=\frac{1-r\delta^2}
  {(1+\delta)(1-r\delta)},
  \qquad
  1-x=\frac{\delta(1-r)}
  {(1+\delta)(1-r\delta)}.
\]
Since $r>0$, every such boundary offer satisfies
\[
  x>x^{\mathrm{Rub}}.
\]

Thus every stationary candidate with a binding acceptance condition lies strictly to the right of the calibrated equilibrium interval.

Let
\[
  r_R=\beta_\delta H_\delta(x^{\mathrm{Rub}}),
  \qquad
  q_R=1-r_R.
\]
Because $C\geq\beta_\delta$, $x>x^{\mathrm{Rub}}$, and
$H_\delta$ is strictly increasing,
\[
  r=C H_\delta(x)>r_R.
\]
At the calibrated Rubinstein crossing,
\begin{align*}
  K(x^{\mathrm{Rub}},\beta_\delta)
  &=G(x^{\mathrm{Rub}},\beta_\delta)\\
  &=\frac{\delta^2q_R(1+r_R)}
  {(1+\delta)(1-r_R^2\delta^2)}\\
  &=\frac{\delta^2q_R}
  {(1+\delta)(1-r_R\delta)}
  \frac{1+r_R}{1+r_R\delta}.
\end{align*}
The function
\[
  f(r)=\frac{1-r}{1-r\delta}
\]
is strictly decreasing because
\[
  f'(r)=-\frac{1-\delta}{(1-r\delta)^2}<0.
\]
Therefore,
\begin{align*}
  \delta(1-x)
  &=\frac{\delta^2}{1+\delta}f(r)\\
  &<\frac{\delta^2}{1+\delta}f(r_R)\\
  &=\frac{\delta^2q_R}
  {(1+\delta)(1-r_R\delta)}
  <K(x^{\mathrm{Rub}},\beta_\delta),
\end{align*}
where the final inequality uses
$(1+r_R)/(1+r_R\delta)>1$.

For $C\geq\beta_\delta$,
\[
  K(x^{\mathrm{Rub}},C)
  \geq K(x^{\mathrm{Rub}},\beta_\delta).
\]
Moreover, Lemma~\ref{lem:alternating-K}, concavity of $K$ on
$[x^{\mathrm{Rub}},1]$, and
$K(1,C)>K(x^{\mathrm{Rub}},C)$ imply
\[
  K(x,C)\geq K(x^{\mathrm{Rub}},C).
\]
Hence
\[
  K(x,C)>\delta(1-x)=\delta V_R.
\]
At the boundary,
\[
  U'(x)
  =p_C'(x)\bigl[K(x,C)-\delta V_R\bigr]<0.
\]
For fixed continuation play, lowering $x$ weakly relaxes the responder's acceptance inequality.

A slightly lower proposer share remains acceptable and strictly increases the
proposer's payoff. Thus the acceptance boundary cannot support a stationary
equilibrium.
\end{proof}

\subsection{Main equilibrium theorem for Game II}
\label{app:game-ii-main-theorem}

The preceding derivations establish Theorem~\ref{thm:alternating-filter}.

The final step assembles the probability calculation, responder optimality, proposer optimality, and stationary consistency into a subgame-perfect equilibrium argument.

\begin{proof}[Proof of Theorem~\ref{thm:alternating-filter}]
Set $C=C_\nu$. Lemmas~\ref{lem:alternating-unique-crossing} and~\ref{lem:alternating-no-outside-crossings} give a unique stationary crossing on the full proposal domain, and
Lemma~\ref{lem:alternating-acceptance} shows that the offer is accepted.
Lemma~\ref{lem:alternating-global-optimum} proves that it is the proposer's
unique global optimum among all hypothetically accepted offers. A rejected
offer yields only $W=\delta V_R$, whereas the equilibrium offer yields
\[
  W+p_C(x^*)(x^*-W)>W,
\]
because the first-order condition gives
$x^*-W=-p_C(x^*)/p_C'(x^*)>0$.
Lemma~\ref{lem:alternating-no-boundary} excludes a constrained optimum at the
acceptance boundary. Thus the proposal and cutoff response are mutually
optimal after every history. The continuation equations are satisfied by
construction, and stationarity plus the one-stage deviation principle gives
subgame perfection.

For uniqueness, consider any stationary cutoff equilibrium. An on-path rejected proposal would imply $V_P=\delta V_R$, $V_R=\delta V_P$, and hence $V_P=V_R=0$. The proposer could then make a strictly acceptable offer with a small positive proposer share and obtain a strictly positive payoff, a contradiction. Thus the on-path proposal must be accepted.

If the acceptance condition is slack and the proposal is interior, proposer optimality requires $L(x,C)=0$. Lemmas~\ref{lem:alternating-unique-crossing} and~\ref{lem:alternating-no-outside-crossings} imply that the only such proposal is $x^*(C)$. Lemma~\ref{lem:alternating-no-boundary} excludes an optimum at the acceptance boundary. The endpoint $x=0$ cannot be optimal because, for fixed continuation value $W$, $U'_W(0)=1+2C\lambda_\delta W>0$. The endpoint $x=1$ cannot be accepted: it gives the responder zero, whereas an accepted stationary offer with proposer share one gives $V_P>0$ and hence the responder has strictly positive discounted continuation value $\delta V_P$. Acceptance at equality fixes the responder's action at the cutoff. Therefore the stationary equilibrium is unique within the stated cutoff class.

The endpoint identities follow from the two calibrated crossings. Finally,
$C_\nu'=1-\beta_\delta>0$, so
Lemma~\ref{lem:alternating-unique-crossing} and
Proposition~\ref{prop:norm-filter-principle} give strict monotonicity in $\nu$.

Thus the strict decrease of the equilibrium proposer share in $C$ transfers directly to $\nu$, while the calibrated values at $C=\beta_\delta$ and $C=1$ give the two claimed endpoints.
\end{proof}

\section{Proofs for Game III: $N$-Player Unanimity Bargaining}
\label{app:game-iii}

This section proves Theorem~\ref{thm:unanimity-filter}.

The argument proceeds in four stages. We first specify the proposal domain and the equilibrium refinement used to exclude nonresponsive voting profiles from the analyzed equilibrium class. We then derive the implementation probability and the hard-veto property. Finally, we solve the stationary best-response equation, calibrate its endpoints, and verify optimality and uniqueness.

\subsection{Proposal family and equilibrium refinement}
\label{app:game-iii-domain}

There are $N\geq3$ players. A recognized proposer chooses a personal share
$x\in[0,1]$, and every responder is offered the same share:
\[
  A_i^N(x)
  =\left(
      x,
      \frac{1-x}{N-1},
      \ldots,
      \frac{1-x}{N-1}
    \right).
\]
Thus Game III studies the equal-responder proposal family rather than the full
simplex of arbitrary responder-specific offers.

The proposed shares sum to one for every $x$. Hence increasing the proposer's share reduces every responder's share by the same amount, and the strategic proposal problem remains one-dimensional.

Simultaneous unanimity voting admits nonresponsive profiles in which all
responders veto forever, because one responder's unilateral vote may be
nonpivotal. These profiles are not the bargaining equilibria studied here.

\begin{definition}[Agreement SSSPE]
\label{def:agreement-ssspe}
An \emph{agreement symmetric stationary subgame-perfect equilibrium} is a
symmetric stationary equilibrium with pure stationary proposer and responder cutoff strategies satisfying:
\begin{enumerate}
  \item responders use stage-undominated voting, accepting if and only if their
  current share is at least their discounted continuation value;
  \item a responder accepts at equality; and
  \item the on-path proposal is accepted unanimously.
\end{enumerate}
\end{definition}

The first two conditions select the standard responsive cutoff behavior used in
the Baron--Ferejohn benchmark and exclude perpetual-veto equilibria.

Within this refinement, each responder compares the current offered share with the value of returning to the same stationary continuation game. This comparison will produce the acceptance inequality used below.

\subsection{GHZ implementation probability}
\label{app:game-iii-probability}

Let
\[
  \ket{\Psi_N}
  =\frac{\ket{0}^{\otimes N}+\ket{1}^{\otimes N}}{\sqrt2}.
\]
Under unanimous acceptance, and as determined only by the classical proposer, the implementation unit applies $R_y(\theta_\nu(x))$ to the designated qubit, where
\[
  \theta_\nu(x)
  =2\arccos\left(\frac{1}{1+C_\nu\lambda x}\right).
\]
The implementation unit projects onto $\ket{\Psi_N}$.

Thus the classical proposal affects the quantum stage only through the rotation angle. The resulting projection probability is the implementation filter faced by the players after unanimous acceptance.

\begin{lemma}[GHZ pass probability]
\label{lem:unanimity-ghz-probability}
Under unanimous acceptance,
\[
  p_{\nu,N}(x)
  =\frac{1}{(1+C_\nu\lambda x)^2}.
\]
\end{lemma}

\begin{proof}
The projection amplitude is
\begin{align*}
 &\bra{\Psi_N}
 (R_y(\theta_\nu(x))\otimes I^{\otimes N-1})
 \ket{\Psi_N}\\
 &\quad=\frac12\left[
   \bra0R_y(\theta_\nu(x))\ket0
   +\bra1R_y(\theta_\nu(x))\ket1
 \right]\\
 &\quad=\cos\frac{\theta_\nu(x)}{2}.
\end{align*}
Both GHZ branches contribute the same diagonal matrix element of the rotation, so their contributions combine into the displayed cosine amplitude.

Squaring and substituting the angle definition gives the result.
\end{proof}

\subsection{Hard veto}
\label{app:game-iii-veto}

\begin{lemma}[Hard veto in Game III]
\label{lem:unanimity-hard-veto}
If at least one responder vetoes, the GHZ projection succeeds with probability
zero.
\end{lemma}

The proof separates a proper subset of vetoing responders from the case in which every responder vetoes. In the first case orthogonality is immediate, whereas in the second case it follows from cancellation between the two GHZ branches.

\begin{proof}
Suppose first that a nonempty proper subset of responders vetoes. The implementation unit maps each veto message to an $X$ operation on the corresponding responder qubit. Starting
from either $\ket{0}^{\otimes N}$ or $\ket{1}^{\otimes N}$, the resulting responder string contains
both zeros and ones. It is therefore orthogonal to both $\ket{0}^{\otimes N}$ and
$\ket{1}^{\otimes N}$, so its overlap with $\ket{\Psi_N}$ is zero.

If all $N-1$ responders veto, the implementation unit applies $X$ to all responder qubits. The branch originating from $\ket{0}^{\otimes N}$
contains a $\ket{1}^{\otimes N}$ component with coefficient
$+\sin(\theta/2)$, while the branch originating from $\ket{1}^{\otimes N}$ contains a
$\ket{0}^{\otimes N}$ component with coefficient $-\sin(\theta/2)$. These terms cancel
in the projection amplitude. Hence every nonempty veto set gives zero pass
probability.

\end{proof}

Consequently, a veto removes the current implementation payoff completely. The only remaining payoff is the discounted value of the continuation game.

\subsection{Continuation value and responder acceptance}
\label{app:game-iii-continuation}

After any veto or failed projection, no current allocation is paid. Bargaining resumes one period later, payoffs are discounted by $\delta$, and a new proposer is selected independently and uniformly from the $N$ players.

Write $C=C_\nu$ and
\[
  p_C(x)=\frac{1}{(1+C\lambda x)^2}.
\]
With uniform recognition and symmetric stationary play, each player's ex ante
share conditional on implementation is $1/N$. Therefore the continuation value
satisfies
\[
  V_C(x)
  =p_C(x)\frac1N+(1-p_C(x))\delta V_C(x),
\]
so
\[
  V_C(x)
  =\frac{p_C(x)}{N[1-\delta+\delta p_C(x)]}
  =\frac{1}
  {N[(1-\delta)(1+C\lambda x)^2+\delta]}.
\]
The first term in the recursion is the expected share when the current projection succeeds. The second term corresponds to a failed projection followed by the same stationary game one period later.

Define
\[
  G_C(x)=\delta V_C(x)
  =\frac{\delta}
  {N[(1-\delta)(1+C\lambda x)^2+\delta]}.
\]
At a stationary candidate with on-path proposer share $x$, set
\[
z=G_C(x).
\]
An arbitrary proposal with proposer share $y$ is accepted precisely when
\[
  \frac{1-y}{N-1}\geq z.
\]
The left-hand side is the responder's current share, while the right-hand side is the discounted continuation value. This is exactly the responsive cutoff condition imposed by Definition~\ref{def:agreement-ssspe}.

\subsection{Proposer optimization and equilibrium equation}
\label{app:game-iii-equation}

Given discounted continuation value $z$, the proposer payoff from an accepted
share $y$ is
\[
  U_P(y;z)=z+p_C(y)(y-z).
\]

This representation starts from the continuation payoff $z$ and adds the gain $y-z$ whenever implementation succeeds. It therefore isolates the tradeoff between requesting a larger share and lowering the pass probability.
Differentiating gives
\[
  \frac{\partial U_P}{\partial y}
  =\frac{1-C\lambda y+2C\lambda z}
  {(1+C\lambda y)^3}.
\]
The numerator is strictly decreasing in $y$, so the objective is
single-peaked, with unique unconstrained maximizer
\[
  \widehat y=2z+\frac{1}{C\lambda}.
\]
Equivalently,
\[
  K_C(y)=z,
  \qquad
  K_C(y)=\frac{y}{2}-\frac{1}{2C\lambda}.
\]
At a stationary equilibrium, $z=G_C(x)$. Define
\[
  F(C,x)=K_C(x)-G_C(x).
\]

Accordingly, $F(C,x)=0$ is the stationary consistency condition: the proposal $x$ must be optimal when the discounted continuation value generated by that same proposal is $G_C(x)$.
Then
\[
  F_x(C,x)=\frac12-G_{C,x}(x)>0.
\]
More explicitly,
\[
  G_{C,x}(x)
  =-
  \frac{2\delta(1-\delta)C\lambda(1+C\lambda x)}
  {N[(1-\delta)(1+C\lambda x)^2+\delta]^2}<0.
\]
Also,
\[
  \frac{\partial K_C(x)}{\partial C}
  =\frac{1}{2C^2\lambda}>0,
\]
while
\[
  \frac{\partial G_C(x)}{\partial C}
  =-
  \frac{2\delta(1-\delta)\lambda x(1+C\lambda x)}
  {N[(1-\delta)(1+C\lambda x)^2+\delta]^2}
  \leq0.
\]
Hence $F_C(C,x)>0$.

The two derivative signs provide the comparative-statics structure used below. For fixed $C$, strict increase in $x$ permits at most one stationary root. For fixed $x$, increasing $C$ raises $F$, so the root must move toward a smaller proposer share.

\subsection{Calibration and endpoint solutions}
\label{app:game-iii-calibration}

Let
\[
  x^{\mathrm{BF}}
  =1-\frac{(N-1)\delta}{N},
  \qquad
  x^{\mathrm{EQ}}=\frac1N,
  \qquad
  \lambda=\frac{N}{\sqrt{1-\delta}}.
\]

The scale $\lambda$ is chosen to place the strongest-filter root at equal division. The coefficient $\beta$ will then be chosen to place the baseline root at the Baron--Ferejohn share.

At $C=1$, direct substitution gives
\[
  F\left(1,\frac1N\right)=0.
\]
Indeed, with $s=\sqrt{1-\delta}$,
\[
  K_1\left(\frac1N\right)
  =\frac{1-s}{2N},
\]
and
\[
  G_1\left(\frac1N\right)
  =\frac{1-s}{2N}.
\]

The baseline calibration coefficient $\beta=\beta_{N,\delta}\in(0,1)$ is defined by
\[
  F(\beta,x^{\mathrm{BF}})=0.
\]

For readability, the dependence on $N$ and $\delta$ is suppressed below.

\begin{lemma}[Existence and uniqueness of the unanimity calibration]
\label{lem:unanimity-beta}
There is a unique $\beta\in(0,1)$ satisfying
$F(\beta,x^{\mathrm{BF}})=0$.
\end{lemma}

The proof uses strict monotonicity in $C$, so it is sufficient to establish opposite signs at the two ends of the coefficient interval.

\begin{proof}
For fixed $x=x^{\mathrm{BF}}$, $F(C,x)$ is strictly increasing in $C$. As
$C\downarrow0$,
\[
  K_C(x^{\mathrm{BF}})
  =\frac{x^{\mathrm{BF}}}{2}-\frac{1}{2C\lambda}
  \longrightarrow-\infty,
\]
while $G_C(x^{\mathrm{BF}})$ remains finite. Hence
$F(C,x^{\mathrm{BF}})\to-\infty$. At $C=1$,
$x^{\mathrm{BF}}>1/N$ and $F(1,x)$ is strictly increasing in $x$, so
\[
  F(1,x^{\mathrm{BF}})
  >F\left(1,\frac1N\right)=0.
\]
Continuity gives existence, and strict monotonicity in $C$ gives uniqueness.
\end{proof}

\subsection{Unique equilibrium share and comparative statics}
\label{app:game-iii-root}

For
\[
  C_\nu=\beta+(1-\beta)\nu,
\]
we have
\[
  F\left(C_\nu,\frac1N\right)
  \leq F\left(1,\frac1N\right)=0
\]
and
\[
  F(C_\nu,x^{\mathrm{BF}})
  \geq F(\beta,x^{\mathrm{BF}})=0.
\]
By continuity, these two inequalities bracket a root between equal division and the Baron--Ferejohn proposer share.

Because $F_x>0$, there is a unique root
\[
  x^*(\nu)\in\left[\frac1N,x^{\mathrm{BF}}\right].
\]
At the endpoints,
\[
  x^*(0)=x^{\mathrm{BF}},
  \qquad
  x^*(1)=\frac1N.
\]
For $0<\nu<1$, both endpoint inequalities are strict, so
\[
  \frac1N<x^*(\nu)<x^{\mathrm{BF}}.
\]
Finally,
\[
  \frac{\dd x^*(\nu)}{\dd\nu}
  =-
  \frac{F_C(C_\nu,x^*(\nu))(1-\beta)}
       {F_x(C_\nu,x^*(\nu))}<0.
\]

Every factor in the ratio is positive apart from the leading minus sign. Therefore stronger filter intensity strictly lowers the equilibrium proposer share and raises the common responder share at every interior value of $\nu$.

\subsection{Optimality and uniqueness within agreement SSSPE}
\label{app:game-iii-optimality}

At the root, every responder accepts because
\[
  \frac{1-x^*}{N-1}
  \geq\frac{1-x^{\mathrm{BF}}}{N-1}
  =\frac{\delta}{N}
  \geq G_C(x^*).
\]
The second inequality follows from
\[
  (1-\delta)(1+C\lambda x^*)^2+\delta\geq1.
\]

The first comparison uses $x^*\leq x^{\mathrm{BF}}$, which ensures that each responder receives at least the benchmark responder share. The second comparison shows that the discounted continuation value cannot exceed $\delta/N$.

For the proposer, let $z=G_C(x^*)$. The equilibrium equation gives
\[
  x^*=2z+\frac{1}{C\lambda},
\]
which is the unique global maximizer of the single-peaked accepted-offer
objective. An unacceptable offer yields only $z$ by the hard-veto lemma, while
\[
  U_P(x^*;z)
  =z+p_C(x^*)(x^*-z)>z
\]
because
\[
  x^*-z=\frac{x^*}{2}+\frac{1}{2C\lambda}>0.
\]

Thus the equilibrium accepted offer gives strictly more than rejection and is also the unique maximizer among accepted offers. This covers both types of unilateral proposer deviation.

The proposal-domain endpoints cannot generate additional agreement equilibria. At the lower endpoint,
\[
\frac{\partial U_P}{\partial y}(0;z)=1+2C\lambda z>0,
\]
so $y=0$ is not optimal. At the upper endpoint, $y=1$ gives every responder zero, while the discounted continuation value is strictly positive, so the proposal cannot be accepted unanimously.

It remains to exclude an equilibrium at the responder acceptance boundary. At
such a boundary,
\[
  x=1-(N-1)G_C(x).
\]
For every $x>0$,
\[
  G_C(x)<\frac{\delta}{N},
\]
so a boundary candidate must satisfy
\[
  x>x^{\mathrm{BF}}.
\]
But
\[
  F(C,x^{\mathrm{BF}})\geq0
\]
and $F$ is strictly increasing in $x$, so $F(C,x)>0$. Thus
\[
  K_C(x)>G_C(x).
\]
Because $K_C$ is strictly increasing, the proposer's unconstrained maximizer
solving $K_C(y)=G_C(x)$ lies strictly below $x$. Every lower offer gives each
responder more and therefore remains acceptable. The proposer consequently has
a profitable downward deviation, so no acceptance-boundary equilibrium exists.

Hence neither an unacceptable proposal nor a proposal at the acceptance boundary can support an agreement SSSPE.

The preceding derivations establish Theorem~\ref{thm:unanimity-filter}.

\begin{proof}[Proof of Theorem~\ref{thm:unanimity-filter}]
The same optimization and acceptance conditions apply following every history within the stationary cutoff class.

Existence, root uniqueness, the endpoint identities, and monotonicity were
proved above. Responder optimality, proposer optimality, and exclusion of a
binding acceptance boundary were also established above. The continuation
value is consistent with uniform recognition and stationary play. After every
veto or failed projection, the continuation game has the same form with a
common discount factor. The one-stage deviation principle therefore gives
subgame perfection.

The proposal-domain endpoint arguments above show that neither endpoint can be optimal in an agreement SSSPE. Any remaining agreement SSSPE must therefore either satisfy the interior
first-order equation or place the proposal at the acceptance boundary. The
first case has the unique root $x^*(\nu)$, and the second case has just been
excluded. This proves uniqueness within the refined equilibrium class.
\end{proof}

\begin{remark}
Without the stage-undominated voting refinement in
Definition~\ref{def:agreement-ssspe}, simultaneous unanimity voting also admits
nonresponsive perpetual-veto equilibria. The theorem intentionally makes no
claim of uniqueness over those profiles.
\end{remark}

\section{CHSH Calibration and Parameter Conventions}
\label{app:chsh}

For a pure two-qubit state
\[
  \ket{\psi_\alpha}
  =\cos\alpha\ket{00}+\sin\alpha\ket{11},
  \qquad\alpha\in\left[0,\frac\pi4\right],
\]
let
\[
  \chi=\sin(2\alpha)
\]
denote its concurrence. The maximal CHSH value is
\[
  S_{\max}=2\sqrt{1+\chi^2}.
\]
The two two-qubit games use different parameterizations of the same underlying
state quantity.

The following identities make that difference explicit and allow a reported CHSH value to be translated back into the corresponding filter parameter.

In Game I,
\[
  \nu=\sin(2\lambda)=\chi,
\]
so
\[
  S_{\max}^{\mathrm{I}}
  =2\sqrt{1+\nu^2},
  \qquad
  \nu=\sqrt{\frac{(S_{\max}^{\mathrm{I}})^2}{4}-1}.
\]

In Game II,
\[
  \nu=\sin^2(2\alpha_\nu)=\chi^2,
\]
so
\[
  S_{\max}^{\mathrm{II}}
  =2\sqrt{1+\nu},
  \qquad
  \nu=\frac{(S_{\max}^{\mathrm{II}})^2}{4}-1.
\]

These identities apply under the maintained pure-state-family and trusted
measurement assumptions. The calibration rounds certify the resource
component; they are not strategic stages of the bargaining games. In Game III,
$\nu$ is a reduced-form filter-strength parameter in $C_\nu$ rather than a
direct entropy or concurrence measure.

\section{Circuit and Reproducibility Details}
\label{app:circuits}

\subsection{Two-qubit projection verification}

For Game II, the rank-one projection onto $\ket{\psi_\nu}$ can be implemented
by applying the inverse of the state-preparation circuit and then measuring in
the computational basis. The run passes exactly when the outcome is $00$. A
veto circuit inserts the prescribed $X$ operation on the responder qubit before the inverse
preparation circuit.

For Game I, the $X$-basis parity test can be implemented by applying a Hadamard
gate to each qubit, measuring in the computational basis, and accepting equal
measurement bits. Equivalently, this measures the observable $X\otimes X$ and
accepts its $+1$ eigenspace.

In both cases, the basis change or inverse-preparation circuit converts the desired projective event into an ordinary computational-basis measurement event. The observed pass frequency can therefore be compared directly with the theoretical projection probability.

\subsection{GHZ verification circuit}

A rank-one GHZ projection can be implemented by applying the inverse of the GHZ
preparation circuit and measuring in the computational basis. A standard
preparation applies $H$ to the first qubit and then CNOT gates from the first
qubit to every other qubit. Verification applies the inverse CNOT sequence and
then $H$ to the first qubit. The run passes exactly when the measured outcome is
$0^N$.

The inverse circuit maps the ideal GHZ state to $\ket{0}^{\otimes N}$. For an arbitrary pure input state, the probability of observing $0^N$ is therefore exactly its squared overlap with the target GHZ state.

\subsection{Recommended hardware reporting fields}

A reproducible component-level hardware report should identify:
\begin{enumerate}
  \item provider, backend, execution date, and calibration snapshot when
  available;
  \item logical-to-physical qubit mapping, transpilation seed, optimization
  level, and compiled circuit depth;
  \item the number of shots and the raw count dictionary for every circuit;
  \item the accepted measurement outcome or outcome set;
  \item the estimator, binomial standard error or confidence interval, and any
  mitigation method;
  \item all circuit source files or OpenQASM representations; and
  \item a clear statement that the hardware experiment validates the quantum
  implementation component rather than executing the full strategic game.
\end{enumerate}

Together, these fields distinguish statistical sampling error from compilation, mapping, calibration, and mitigation effects. They also make clear which part of the theoretical mechanism was tested on hardware.

For veto diagnostics, the ideal pass probability is zero. Any nonzero observed
frequency should be reported as hardware leakage, with the same uncertainty and
circuit metadata as the acceptance circuits.

\section{Glossary of Quantum Concepts}
\label{app:quantum-glossary}

The following definitions summarize the operational meaning of the quantum terms used in the mechanism descriptions and proofs.

\begin{description}

\item[Qubit.]
A two-level quantum system with computational basis states
$\ket{0}$ and $\ket{1}$.

\item[Entanglement.]
For the pure states considered here, a joint state is entangled if it cannot be represented as a product of independent local states.

\item[Projection test.]
A measurement that checks whether a prepared state matches a prescribed
reference state. For a rank-one projection, the pass probability is the
squared overlap with that state.

\item[CHSH test.]
A two-party Bell test that compares observed correlations with the maximum
attainable by local classical models. A value above $2$ certifies nonclassical
correlations under the standard Bell-test assumptions
\citep{bell1964einstein,clauser1969proposed}.

\item[GHZ state.]
The multipartite entangled state
\[
\ket{\mathrm{GHZ}_N}
=
\frac{\ket{0}^{\otimes N}+\ket{1}^{\otimes N}}{\sqrt{2}}.
\]

\item[GHZ verification.]
A projection test that checks coherent overlap with a prescribed GHZ state,
rather than merely checking whether all measured bits are equal
\citep{pallister2018optimal,wei2020verifying}.

\item[Audit round.]
A randomly selected round used to test the quantum implementation resource.
It is not a strategic stage of the bargaining game.

\end{description}

\begin{revision}
\section{Proofs of the Generalization and Robustness Results}
\label{app:general-filter-proof}

This section gives the full statements behind Section~\ref{sec:generalization} and the hardware robustness bound in Section~\ref{sec:hardware} of the main paper.

\paragraph{Protocol and target values.}
Let $S$ be a finite set of public states. State $s$ specifies a proposer
$j(s)$, a compact feasible set $A_s$, and a set of voters.
Known continuous terminal utilities satisfy $0\le u_i^s(a)\le M_i$.
Approval is automatic or follows a monotone voting rule accepting
the all-yes profile, including majority or unanimity.
Success implements the approved outcome and terminates play.
Rejection and implementation failure use the same fixed, offer- and
vote-independent substochastic transition matrix $T$.
Missing row mass means termination with zero payoff.
Agent $i$ discounts each continuation step by $\delta_i\in[0,1)$.
There are no interim payments, positive exit payoffs, or additional
strategic actions. The committed pass law holds conditional on the
information available when agents act. Deterministic target implementation
is allowed, while unpredictability concerns nondegenerate filter outcomes.

Choose feasible public targets $a_s^\star$ and target pass probabilities
$q_s\in(0,1]$. Write $t_i(s)=u_i^s(a_s^\star)$ and
$Q=\operatorname{diag}(q_s)$. Their continuation values and margins are
\begin{align}
 V_i^\star&=[I-(I-Q)\delta_iT]^{-1}Qt_i,\label{eq:general-values}\\
 z_i^\star&=\delta_iTV_i^\star,\qquad
 m_i(s)=t_i(s)-z_i^\star(s).\nonumber
\end{align}
The inverse exists by discounting. A \emph{responsive stationary Markov
equilibrium} requires every voter to accept exactly when
$u_i^s(a)\ge\delta_i(TV_i)(s)$, including when nonpivotal or indifferent.
This explicitly selects a voting refinement.

Let $D_s(a)$ be continuous, nonnegative, and zero only at $a_s^\star$.
Suppose utility gains obey the one-sided bound
\begin{equation}
 u_i^s(a)-t_i(s)\le L_i(s)D_s(a),\qquad L_i(s)\ge0.
 \label{eq:general-gain}
\end{equation}
For linear shares and $D_s(a)=\|a-a_s^\star\|_\infty$, take $L_i(s)=1$.
Use the filter
\begin{equation}
 p_s(a)=q_sf_s(D_s(a)),\qquad f_s(0)=1,\quad 0\le f_s\le1,
 \label{eq:general-filter}
\end{equation}
with continuous attenuation functions $f_s$.

\begin{generaltheorem}[Global implementation certificate]
\label{thm:general-filter}
Let $\mathcal C$ contain every possible proposer and, in each state,
enough voters to guarantee approval regardless of the other votes.
For automatic approval only the proposer condition is needed.
Suppose $m_i(s)>0$ and Eq.~\eqref{eq:general-gain} hold for every
$i\in\mathcal C$ and every state. If
\begin{equation}
 f_s(d)(1+\alpha_sd)<1,\qquad
 \alpha_s=\max_{i\in\mathcal C}\frac{L_i(s)}{m_i(s)}
 \label{eq:general-certificate}
\end{equation}
for every positive feasible distance $d$, a responsive stationary
subgame-perfect equilibrium exists.
Every responsive stationary Markov equilibrium proposes $a_s^\star$
with probability one and has values $V_i^\star$ for all agents.
\end{generaltheorem}

For $\kappa_s>0$ with $\kappa_s\ge\alpha_s$, the exponential
$f_s(d)=e^{-\kappa_sd}$ satisfies the certificate because
$(1+\alpha_s d)e^{-\kappa_sd}<1$ for $d>0$.
This gives an explicit global construction without symmetric roles.

\begin{generalcorollary}[Immediate implementation of entitlements]
\label{cor:lossless}
For linear shares on the full simplex
$\Delta_N=\{a\ge0:\sum_i a_i=1\}$, fix positive public entitlements
$w_i$ summing to one and use the same target $w$ in every state.
Then
\begin{equation}
 p_s(a)=e^{-\kappa\|a-w\|_\infty},\qquad
 \kappa\ge\max_i\frac{1}{(1-\delta_i)w_i}
 \label{eq:lossless-filter}
\end{equation}
implements $w$ immediately in every responsive stationary Markov
equilibrium.
\end{generalcorollary}

\noindent\emph{Reason.}
Set $q_s=1$. Then $V_i^\star=w_i\mathbf1$ and
$m_i(s)=w_i[1-\delta_i(T\mathbf1)(s)]\ge(1-\delta_i)w_i>0$.
Theorem~\ref{thm:general-filter} applies with all agents certified.
For equality and a common discount, $\kappa\ge N/(1-\delta)$ suffices.
The resulting total surplus is $1$, with no delay: off-path risk
deters deviations without an equilibrium efficiency loss. This does not remove the costs of the original
families or reproduce their calibrated paths in $\nu$.

\begin{generalproposition}[Conditional robustness of incentives]
\label{prop:filter-robustness}
Keep the extensive form, information, utilities, continuation rule,
and binding approval gate unchanged. If only the pass law changes and
$|\widetilde p(a,h)-p(a,h)|\le\varepsilon$ uniformly over all approved
outcomes and histories $h$, any ideal SPE remains an approximate SPE:
in every continuation subgame, agent $i$'s gain from any unilateral
deviation is at most
\begin{equation}
 \eta_i=\frac{2\varepsilon M_i}{1-\delta_i}.
 \label{eq:filter-regret}
\end{equation}
\end{generalproposition}

The proof couples the two games until the first differing pass outcome.
Each value of each fixed strategy profile changes by at most
$\varepsilon M_i/(1-\delta_i)$, giving the stated two-profile bound.
Note that this controls deviation gains, but not the equilibrium allocation distance. Also, finite hardware samples do not establish its uniform premise.

The construction uses publicly known utilities and externally chosen
targets. It requires neither equal responder shares nor unanimity,
but does not establish private-information elicitation, voluntary
adoption, unrestricted SPE uniqueness, or learning convergence.
Its strategic guarantee is compatible with faithful classical sampling.

\paragraph{Proof of Theorem~\ref{thm:general-filter}.}
Fix a certified agent $i\in\mathcal C$ and a state, suppressing state
indices. For any $a\ne a^\star$, the utility-gain bound and certificate imply
\begin{equation}
\begin{aligned}
p(a)[u_i(a)-z_i^\star]
&\le qf(D(a))[m_i+L_iD(a)]\\
&<qm_i.
\end{aligned}
\label{app:eq:global-gap}
\end{equation}
At the target continuation values, every proposer therefore strictly
prefers the target to any other hypothetically approved offer or rejection.
The certified winning coalition approves the target because its margins
are positive. At every offer, responsive votes are best replies:
when pivotal and $p(a)>0$, the payoff difference has the sign of
$u_i(a)-z_i^\star$; otherwise voting is payoff-indifferent. The target
Bellman equations and the one-stage deviation principle for bounded
discounted payoffs establish the stated SPE.

For uniqueness, give a controller the power to choose all outcomes
and force approval or rejection solely for agent $i$'s benefit. Put
$c_W=\delta_iTW$ and define
\begin{equation}
\begin{aligned}
(\mathcal B_iW)(s)
&=\max\bigl\{c_W(s),\\
&\quad\sup_{a\in A_s}[p_s(a)u_i^s(a)\\
&\qquad +(1-p_s(a))c_W(s)]\bigr\}.
\end{aligned}
\label{app:eq:controller}
\end{equation}
This monotone operator is a sup-norm contraction with modulus at most
$\delta_i$. Equation~\eqref{app:eq:global-gap} gives
$\mathcal B_iV_i^\star=V_i^\star$.
Every actual stationary equilibrium satisfies
$V_i\le\mathcal B_iV_i$, since its accepted and rejected outcomes
are controller options. Iteration yields $V_i\le V_i^\star$, hence
$c_i=\delta_iTV_i\le z_i^\star$.
The certified coalition consequently still approves the target.
At continuation $c\le z_i^\star$, a proposer's target-minus-deviation
payoff difference for any non-target approved offer is
\begin{equation}
\begin{aligned}
\operatorname{Gap}(c)
&=qm_i-p(a)[u_i(a)-z_i^\star]\\
&\quad +(q-p(a))(z_i^\star-c)>0.
\end{aligned}
\end{equation}
The first line is strictly positive by Eq.~\eqref{app:eq:global-gap},
and the second is nonnegative because $p(a)\le q$.
Rejection is also strictly worse. Thus all proposals equal the target,
including under mixed strategies. All agents' values then solve the
target Bellman equations, including agents outside $\mathcal C$.
This proves uniqueness in the stated responsive stationary class.

For the exponential filter, $\kappa_s>0$ and
$\kappa_s\ge\alpha_s$ imply the certificate because
$(1+x)e^{-x}<1$ for $x>0$.
When $\alpha_s=0$, strictness follows directly from $\kappa_s>0$.

\paragraph{Proof of Corollary~\ref{cor:lossless}.}
With $q_s=1$ and target $w$ in every state,
$V_i^\star=w_i\mathbf1$ and
\[
m_i(s)=w_i[1-\delta_i(T\mathbf1)(s)]
\ge(1-\delta_i)w_i>0.
\]
Theorem~\ref{thm:general-filter} applies with every agent certified and $L_i=1$.
The target passes with certainty on the first attempt.

\paragraph{Proof of Proposition~\ref{prop:filter-robustness}.}
Fix a strategy profile and a continuation history. Couple the ideal
and perturbed processes using identical strategy randomizations and
unchanged transitions until their first differing pass outcome.
The conditional probability of a first mismatch at attempt $t$ is at
most $\varepsilon$. After a mismatch, both normalized remaining
payoffs lie in $[0,M_i]$. Therefore
\[
|\widetilde U_i(\sigma\mid h)-U_i(\sigma\mid h)|
\le\varepsilon M_i\sum_{t\ge0}\delta_i^t
=\frac{\varepsilon M_i}{1-\delta_i}.
\]
Apply this bound to both the ideal equilibrium profile and an arbitrary
unilateral deviation, then use optimality in the ideal subgame. This
gives $2\varepsilon M_i/(1-\delta_i)$ in every continuation subgame.
For one-shot Game I take $\delta_i=0$. The premise requires uniform
conditional error control, including off-path offers. Finite hardware
samples do not establish it. The conclusion bounds deviation gains,
not displacement of exact noisy equilibria.

\section{Clarifications of Scope and Implementation}
\label{app:reviewer-clarifications}

\paragraph{Implementation contract.}
Implementation requires classical approval AND circuit pass. The strategic premise is the announced pass law conditional on agents' information, not aggregate frequencies. Bell tests exclude local prearranged-output models under their stated assumptions; GHZ verification assesses the shared state. Neither certifies message mapping, faithful execution, or selective reporting. Valid audit states can coexist with biased bargaining outputs. Distributed execution therefore requires trusted or constrained interfaces; unrestricted quantum actions, withholding, and false reports are outside the analyzed action space. Classical randomizers and cryptographic implementations remain alternatives. Appendix~\ref{app:chsh}'s inversions concern the model's $S_{\max}$, not an arbitrary noisy observation. The IBM experiments test components, not audits or equilibrium robustness. Binding classical consent prevents veto leakage from implementing rejected offers but does not correct accepted-offer probability errors.

\paragraph{Equilibrium scope.}
In Game II, Appendix~\ref{app:game-ii-crossing}'s residual $L=K-G$ is the $F$ of main-text Proposition~\ref{prop:norm-filter-principle}. Game III uses $F=K-G$ explicitly. Both include continuation values. The new full-vector construction requires a different pass law. It does not extend the original scalar filter's uniqueness claim beyond equal-responder offers and responsive voting. Equal $\nu$ values across games imply neither equal physical resources nor equal welfare costs.

\paragraph{Relation to incentive design.}
Joint incentive and strategy updates are studied by \citet{liu2022inducing}, and dynamic mechanisms with strategic reporting by \citet{zhang2021automated}. Here the focus is post-decision bargaining filters with global continuation-consistent guarantees and explicit physical realizations. No convergence guarantee for arbitrary learned policies is established.
\end{revision}

\end{document}